\documentclass[aps,prl,reprint,nobibnotes,nofootinbib,floatfix]{revtex4-2}
\usepackage{amsmath,amssymb,booktabs,microtype}
\usepackage{tikz}
\usetikzlibrary{calc,decorations.pathmorphing}
\usepackage{array}
\usepackage[colorlinks=true,linkcolor=blue!60!black,citecolor=blue!60!black,urlcolor=blue!60!black]{hyperref}
\usepackage{iftex}
\ifPDFTeX
  \usepackage{CJKutf8}
  \newcommand{\cjkname}[1]{#1}
  \newenvironment{authornames}{\begin{CJK*}{UTF8}{gbsn}}{\end{CJK*}}
\else

  \usepackage{fontspec}
  \IfFontExistsTF{Noto Serif CJK SC}
    {\newfontfamily\authorCJKfont{Noto Serif CJK SC}}
    {\newfontfamily\authorCJKfont{FandolSong-Regular}}
  \newcommand{\cjkname}[1]{{\authorCJKfont #1}}
  \newenvironment{authornames}{}{}
\fi
\usepackage{shuffle}
\newcommand{\Sym}{\mathcal{S}}
\newcommand{\tr}{\operatorname{tr}}
\newcommand{\spn}{\operatorname{span}}
\newcommand{\rev}{\operatorname{rev}}
\newcommand{\cT}{\mathcal T}
\newcommand{\cR}{\mathcal R}
\newcommand{\cB}{\mathcal B}
\newcommand{\cO}{\mathcal O}
\newcommand{\dl}{\mathrm d\log}
\newcommand{\papertitle}{Symbols of the four-loop MHV and three-loop NMHV octagons}
\usepackage{xcolor}
\definecolor{alblue}{rgb}{0.0,0.28,0.72}
\newcommand{\bl}[1]{\textcolor{alblue}{#1}}
\newcommand{\br}[1]{\langle #1\rangle}
\newcommand{\dd}{\mathrm d}
\newcommand{\dlog}{\mathrm d\log}

\newcommand{\QQ}{\mathbb Q}

\newcommand{\cV}{\mathcal V}
\newcommand{\cH}{\mathcal H}
\newcommand{\cyc}{\mathsf c}
\newcommand{\refl}{\mathsf r}
\newcommand{\parop}{\mathsf p}

\usepackage{xcolor}

\hypersetup{pdftitle={Symbols of the four-loop MHV and three-loop NMHV octagons}}

\begin{document}

\begin{authornames}
\title{\papertitle}

\author{Qu Cao (\cjkname{曹趣})}
\email{caoqu@westlake.edu.cn}
\author{Song He (\cjkname{何颂})}
\email{songhe@itp.ac.cn}
\author{Xuhang Jiang (\cjkname{姜旭航})}
\email{phamapku14@gmail.com}
\author{Jiahao Liu (\cjkname{刘家昊})}
\email{liujiahao@itp.ac.cn}
\affiliation{
Department of Physics, School of Science, Westlake University, Hangzhou 310030, China\\
New Cornerstone Laboratory, Institute of Theoretical Physics, Chinese Academy of Sciences, Beijing 100190, China\\
School of Physical Sciences, University of Chinese Academy of Sciences, Beijing 100049, China}
\begin{abstract}
At eight points in planar $\mathcal N=4$ super Yang--Mills theory, we bootstrap the symbols of the four-loop maximally helicity-violating (MHV) amplitude and the three-loop next-to-MHV (NMHV) amplitude. Both amplitudes
enter the super Wilson loop at the same perturbative order. The MHV symbol contains all four square roots suggested by tropical geometry, whereas the NMHV symbol contains only the two familiar four-mass-box roots. We trace the two additional roots to a cut of an
ordered Wilson-loop graph. The cut defines a Schubert problem for null quadrilaterals on alternating edges of
the octagon. Integrability and the first- and final-entry conditions exclude these roots from the three-loop NMHV symbol and confine their odd letters to the two central entries of the four-loop MHV symbol. The contribution of each new root factorizes into two weight-four tensors and exhibits antipodal symmetry. The MHV and NMHV symbols agree with independent predictions in the multi-Regge limit. The MHV symbol also passes further checks of the leading collinear logarithm in two-dimensional kinematics and of triple-collinear factorization.
\end{abstract}

\maketitle
\end{authornames}

\emph{Introduction.---}%
Which square roots occur in eight-point scattering amplitudes, and what is their geometric origin? We address these questions using the symbol bootstrap, which exploits the allowed singularities, symmetries, and factorization limits of amplitudes~\cite{hexagon-bootstrap,steinmann-prl,qcd-bootstrap}. In planar $\mathcal N=4$ super Yang--Mills theory, it has reached high loop orders at six and seven points~\cite{hexagon67,hexagon-nmhv7,heptagon,heptagon5,Claude:2026nine,He:2026nine,He:2026xhz}. Eight points present a new challenge. The $\mathrm{Gr}(4,8)$ cluster algebra is infinite, and some symbol letters depend on square roots that cannot be rationalized in momentum twistors. Tropical geometry supplies finite candidate alphabets, including two quadratic roots beyond the familiar four-mass-box roots~\cite{rat,tropical,arkani-hamed-lam-spradlin,limits}. Establishing which of these letters occur in amplitudes tests the proposed connection between tropical geometry and scattering singularities.

The two-loop MHV octagon has a rational symbol~\cite{r2,integrated}. The two-loop NMHV and three-loop MHV octagons involve the same two four-mass roots, with nine independent Galois-odd letters on each quadratic cover~\cite{twoloop,nmhvall,mhv3}. A recent bootstrap for $L$-loop $\mathrm{N}^k\mathrm{MHV}$ amplitudes with $k+L=3$ determines both families of symbols through twelve points~\cite{Cao:2026pey}. At $k+L=4$, the Ward identity yields the two-loop $\mathrm{N}^2\mathrm{MHV}$ octagon symbol~\cite{Cao:2026gnc}. Here we extend the MHV and NMHV octagon results by one loop, obtaining the symbols of the four-loop MHV remainder and the three-loop BDS-normalized NMHV superamplitude in generic four-dimensional kinematics. Both enter the super Wilson loop at order $a^4$~\cite{superwl,superloop}, with $a=g_{\rm YM}^2N_c/(16\pi^2)$. Yet the four-loop MHV symbol contains all four candidate square roots, whereas the three-loop NMHV symbol contains only the two associated with the four-mass boxes. We explain this difference by following the integrability constraints inward from the two ends of each symbol.

\emph{Alphabet and amplitudes.---}%
We use dual coordinates $p_i=x_{i+1}-x_i$ and momentum twistors~\cite{hodges}. Each $Z_i\in\mathbb C^4\setminus\{0\}$ is a homogeneous representative of a point in $\mathbb{CP}^3$. The four-bracket is $\langle ijkl\rangle=\det(Z_i,Z_j,Z_k,Z_l)$. The dual point $x_i$ corresponds to the line $(Z_{i-1}Z_i)$, and we take $Z_{i+8}=-Z_i$, which preserves positivity of ordered four-brackets under cyclic shifts for positive data. The dihedral group $D_8$ is generated by $\cyc:i\mapsto i+1$ and $\refl:i\mapsto9-i$.
We factor out the tree-level MHV superamplitude and the scalar Bern--Dixon--Smirnov (BDS) ansatz $M_8^{\rm BDS}$~\cite{bds} from the eight-point superamplitude,
\begin{equation}\label{eq:BDS}
 \begin{aligned}
  \mathcal A_8
   &=\mathcal A_{8,\mathrm{MHV}}^{\mathrm{tree}}\,M_8^{\rm BDS}
      \bigl(e^{\cR_8}+\cB_8+\cdots\bigr),
 \end{aligned}
\end{equation}
where $\cR_8$ is the MHV remainder and $\cB_8=\sum_{I=1}^{35}\mathcal Y_I\,b_I$ is the BDS-normalized NMHV component. The five-bracket $R$-invariants~\cite{dhks-r-invariants,mason-skinner,all-loop-integrand} $\mathcal Y_I=[1ijkl]$, with $2\le i<j<k<l\le8$, carry the Grassmann dependence of $\cB_8$, and the $b_I$ are scalar functions.

For a weight-$w$ function $F$, its symbol is a linear combination
\begin{equation}
 \Sym(F)=\sum_{a_1,\ldots,a_w}c_{a_1\cdots a_w}
 [a_1]\otimes\cdots\otimes[a_w],
 \label{eq:symbol-ansatz}
\end{equation}
where the letters $a_i$ specify logarithmic differentials and $[ab]=[a]+[b]$~\cite{symbol}. The $L$-loop scalar functions have weight $w=2L$. We write $R_L=\Sym(\cR_8^{(L)})$ and $B_L=\sum_I \mathcal Y_I\,\Sym(b_I^{(L)})$.

The minimal tropical fan gives 280 homogeneous factors~\cite{tropical}. We combine them into 272 independent rational letters that are invariant under rescalings of the eight momentum twistors. For each of the four square roots $r_s=\sqrt{\Delta_s}$, with $s\in\{A,B,C,D\}$, the candidate alphabet includes one root logarithm and nine Galois-odd letters,
\begin{equation}
 [r_s]=\tfrac12[\Delta_s],\qquad
 \ell_{s,j}=\frac{P_{s,j}+Q_{s,j}r_s}{P_{s,j}-Q_{s,j}r_s},
 \label{eq:alphabet-odd}
\end{equation}
with $j=1,\ldots,9$ and rational $P_{s,j},Q_{s,j}$. Under $r_s\mapsto-r_s$, $\mathrm d\log\ell_{s,j}$ is odd and $\mathrm d\log r_s$ is even. This grading is distinct from spacetime parity. Adding the letters associated with the two four-mass-box roots to the rational letters gives the 292-letter alphabet $A_{\rm box}$. The letters associated with two additional roots from a finer tropical fan enlarge it to the 312-letter alphabet $A_{\rm full}$. We test both helicities on $A_{\rm full}$ before reducing the NMHV alphabet to $A_{\rm box}$ (Table~\ref{tab:fields}).

\begin{table}[tbp]
\centering\footnotesize
\begin{tabular}{@{}lrrrr@{}}
\toprule
Alphabet or result & Rational & Roots & Odd & Total \\
\midrule
MHV input $A_{\rm full}$ & 272 & 4 & 36 & 312 \\
Four-loop MHV $R_4$ & 256 & 2 & 32 & 290 \\
\midrule
NMHV input $A_{\rm box}$ & 272 & 2 & 18 & 292 \\
Three-loop NMHV $B_3$ & 248 & 2 & 18 & 268 \\
\bottomrule
\end{tabular}
\caption{Input alphabets and actual letter support in the chosen logarithmic bases. Root logs are listed separately although their differentials are rational. The two root logs present in $R_4$ belong to the four-mass boxes. The two new roots enter through odd letters.}
\label{tab:fields}
\end{table}

\emph{Integrability, first and final entries.---}%
Integrability requires that replacing each adjacent pair of symbol entries by $\mathrm d\log a_i\wedge\mathrm d\log a_{i+1}$ yields zero, with the remaining entries held fixed. The first entries of $R_L$ and $B_L$ are restricted to dual conformal combinations of the 20 nonvanishing Mandelstam invariants $x_{ij}^2$, forming a twelve-dimensional space.

The final-entry constraints follow from the $\bar Q$ equation~\cite{ward,nmhvall}. For the MHV remainder, the final-entry space is 24-dimensional, generated by dual conformal ratios of four-brackets $\langle i{-}1\,i\,i{+}1\,j\rangle$. For NMHV, these constraints couple the final entries to their five-bracket coefficients and act on the full superamplitude.

We also impose $D_8$ symmetry and require both symbols to be invariant under each of the four square-root sign flips. Details of these constraints and their implementation for the minimally normalized amplitudes are given in the Supplemental Material~\cite{supplement}.

\emph{Why the two helicities differ.---}%
For each new square root $r_s$, the $12\times9$ wedge products between the first-entry differentials and the associated odd-letter differentials are linearly independent over constants. This excludes these odd letters from the second slot. Appending such a letter to an allowed two-entry prefix gives full column rank again, excluding these letters from the third slot. Taking residues of the integrability equations at $r_s=0$ also excludes the bare root logarithms $[r_C]$ and $[r_D]$ for both helicities. We next analyze integrability starting from the final entry.

For three-loop NMHV, the sixth entry is rational. Integrability in slots $(5,6)$ and the $\bar Q$ constraints coupling final letters to five-brackets exclude new odd letters from the fifth slot. Only the fourth slot remains. The allowed weight-four prefix ending in an odd letter associated with $r_s$ is unique up to normalization. We denote it by $F_s$, which decomposes into four linearly independent weight-three tensors paired with four logarithmic differentials. At fixed final entry the same fifth-entry form must wedge to zero with all four. Already two are generically independent, so the form vanishes. Let $V_6(A)$ denote the weight-six NMHV symbol space on alphabet $A$ subject only to integrability and the first- and final-entry conditions. We thus obtain
\begin{equation}
 V_6(A_{\rm full})=V_6(A_{\rm box}).
 \label{eq:main-V}
\end{equation}
This holds before imposing any further constraints, such as extended Steinmann relations, discrete symmetries, or collinear limits.

For MHV, integrability with the final entry excludes odd letters from the last three slots. At weight eight this leaves slots $2$--$5$ for four-mass odd letters and only $4,5$ for the new ones. Galois invariance requires the latter to occur in pairs associated with the same square root.

\begin{figure}[tbp]
\centering
\begin{tikzpicture}[x=1cm,y=1cm,line cap=round,line join=round,font=\footnotesize]
\definecolor{esink}{HTML}{263E50}
\definecolor{esslate}{HTML}{8496A1}
\definecolor{esteal}{HTML}{087C79}
\definecolor{escopper}{HTML}{B65B32}
\foreach \dx/\panel in {0/a,4.05/b}{
 \begin{scope}[xshift=\dx cm]
  \foreach \i in {1,...,8}
   \coordinate (v\i) at ({112.5-45*(\i-1)}:1.08);
  \draw[esslate,line width=.6pt]
   (v1)--(v2)--(v3)--(v4)--(v5)--(v6)--(v7)--(v8)--cycle;
  \foreach \i in {1,...,8}
   \fill[esslate] (v\i) circle (1pt);
  \draw[esteal,line width=1.2pt] (v1)--(v4);
  \def\overlapPanel{a}
  \ifx\panel\overlapPanel
   \draw[escopper,line width=1.2pt] (v2)--(v5);
   \foreach \i in {1,2,4,5}
    \node[text=esink,inner sep=1pt] at ({112.5-45*(\i-1)}:1.32) {$x_{\i}$};
   \node[text=esink] at (0,-1.58) {\textbf{(a)}\enspace Overlapping};
   \node[text=esteal] at (-.51,-1.94) {$s_{123}$};
   \node[text=escopper] at (.51,-1.94) {$s_{234}$};
  \else
   \draw[escopper,line width=1.2pt] (v1)--(v5);
   \foreach \i in {1,4,5}
    \node[text=esink,inner sep=1pt] at ({112.5-45*(\i-1)}:1.32) {$x_{\i}$};
   \node[text=esink] at (0,-1.58) {\textbf{(b)}\enspace Nested};
   \node[text=esteal] at (-.51,-1.94) {$s_{123}$};
   \node[text=escopper] at (.51,-1.94) {$s_{1234}$};
  \fi
 \end{scope}
}
\end{tikzpicture}
\caption{Channel geometry in the dual octagon. (a) The diagonals for $s_{123}=x_{14}^2$ and $s_{234}=x_{25}^2$ cross. Their consecutive discontinuities vanish. (b) The nested channels $s_{123}$ and $s_{1234}=x_{15}^2$ share an endpoint and are not forbidden by the Steinmann relations. The extended relations impose the overlapping-channel restriction at every adjacent pair of symbol entries.}
\label{fig:steinmann}
\end{figure}
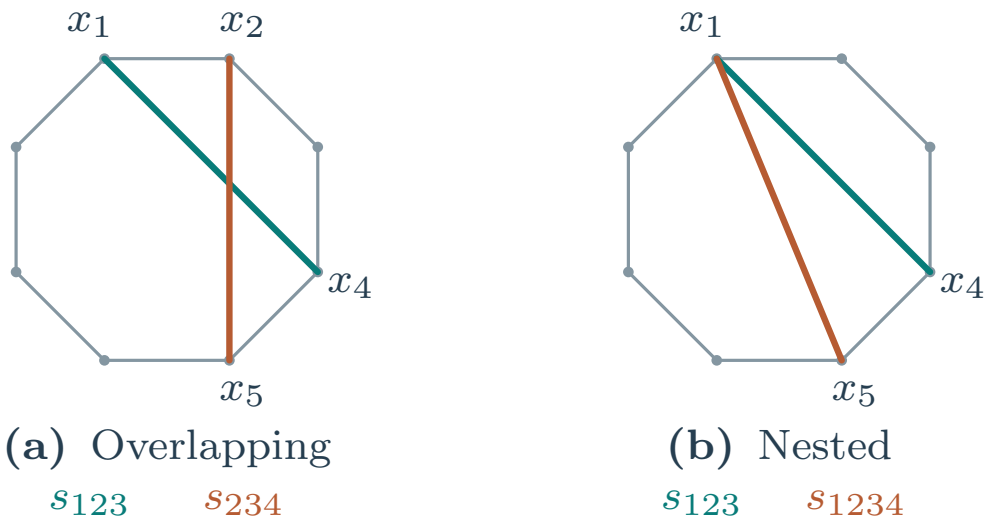

\emph{Extended Steinmann relations.---}%
The Steinmann relations constrain successive discontinuities in partially overlapping energy channels~\cite{steinmann-original-1,steinmann-original-2,steinmann-prl}. For planar multi-particle channels $x_{ij}^2$ and $x_{kl}^2$, overlap means that the endpoints interlace, $i<k<j<l$ cyclically. The corresponding momentum sets intersect, but neither contains the other. For example, $s_{123}=x_{14}^2$ and $s_{234}=x_{25}^2$ overlap, whereas $s_{123}$ and $s_{1234}$ are nested (Fig.~\ref{fig:steinmann}). A suitably infrared-normalized amplitude $\mathcal E$ obeys
\begin{equation}
 \operatorname{Disc}_{s_{123}}\operatorname{Disc}_{s_{234}}
 \mathcal E=0,
 \label{eq:steinmann-example}
\end{equation}
and likewise with the discontinuities reversed.

The original relations constrain the first two entries. Their extension imposes the same restriction on every adjacent pair~\cite{cosmicES}. We adopt this stronger condition as a bootstrap input, supported by lower-loop octagons and higher-loop six- and seven-point amplitudes~\cite{heptagon,es}.

Logarithms of several rational and algebraic letters can contribute to the discontinuity in the same channel. Their contributions can cancel~\cite{es}. We therefore impose the relations on the channel discontinuities of the complete symbol, with consistent choices of sheets.

The choice of infrared normalization is also essential. Dividing out an infrared factor that depends only on adjacent two-particle invariants preserves the relevant multi-particle discontinuities~\cite{minsub}. At symbol level, this minimally normalized four-loop MHV amplitude is
\begin{align}
 E_4&=R_4+N_4,\nonumber\\
 N_4&=E_1\shuffle R_3+\tfrac12R_2\shuffle R_2+\tfrac12E_1^{\shuffle2}\shuffle R_2
       +\tfrac1{24}E_1^{\shuffle4},
 \label{eq:mhvnorm}
\end{align}
where $\shuffle$ denotes the shuffle product and $E_1$ is the known one-loop symbol. Extended Steinmann relations are homogeneous for $E_4$. For the remainder $R_4$, they become inhomogeneous, receiving contributions from the known lower-loop terms in $N_4$. We retain these terms and make the analogous conversion for NMHV before imposing the relations~\cite{supplement}.

\emph{Determining the symbols.---}%
We sew prefix and suffix spaces as in Refs.~\cite{heptagon5,jumpstartSYM}. For $E_4$, joining 40\,256 weight-five prefixes to 8642 weight-three suffixes subject to the conditions above leaves three parameters. Matching the adjacent two-particle collinear limit to the known seven-point amplitude fixes all three~\cite{heptagon}. Subtracting $N_4$ gives $R_4$. Since $N_4$ contains no new odd letters, the new-root sector is identical in $E_4$ and $R_4$.

For the minimally normalized NMHV symbol $E_{{\rm NMHV},3}$, we combine the same weight-five prefixes with the 861-dimensional final-entry space allowed by the $\bar Q$ constraints. After normalization matching and restriction to the Galois-even sector, sewing across slots five and six and imposing $D_8$ symmetry leave 43 parameters (Table~\ref{tab:bootstrap-flow}). Canceling the 50 spurious poles of individual five-brackets imposes 41 independent constraints. Matching all 15 independent seven-point components~\cite{heptagon} in the adjacent collinear limit fixes the remaining two parameters. Subtracting the known lower-loop terms $C^{(3)}$ gives $B_3$. Four seeds and their dihedral images generate its 35 independent five-bracket components (Sec.~\ref{sup:nmhv-components}).

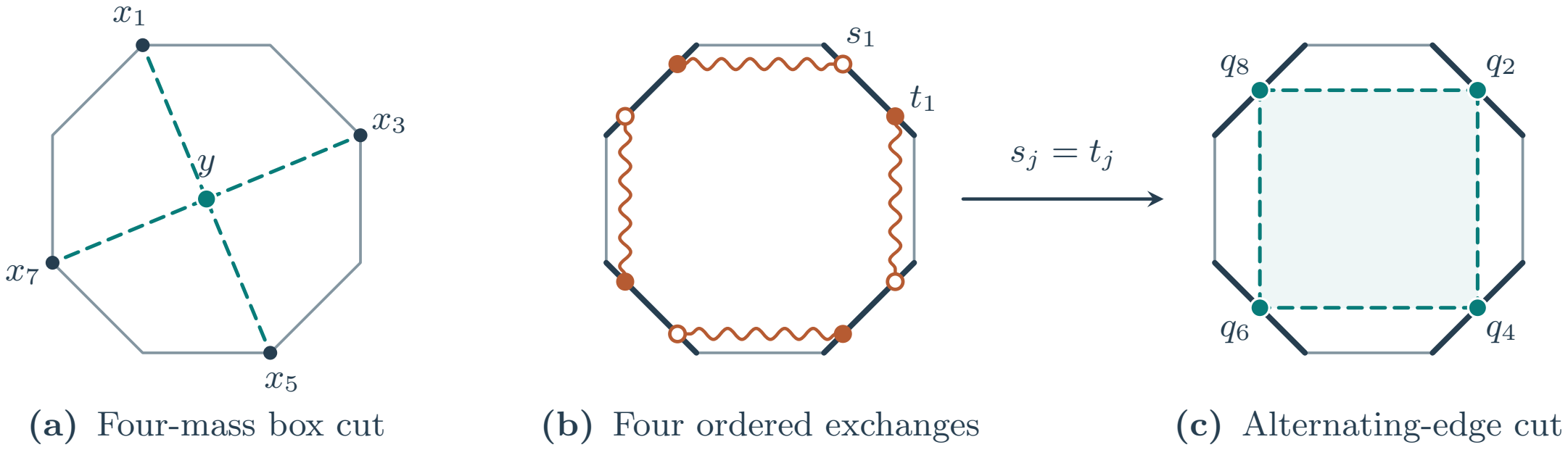
\begin{figure*}[t]
\centering
\begin{tikzpicture}[x=1cm,y=1cm,line cap=round,line join=round,font=\small]
\definecolor{figink}{HTML}{263E50}
\definecolor{figslate}{HTML}{8496A1}
\definecolor{figteal}{HTML}{087C79}
\definecolor{figcopper}{HTML}{B65B32}
\tikzset{
  octagon/.style={draw=figslate,line width=.7pt},
  marked edge/.style={draw=figink,line width=1.45pt},
  null line/.style={draw=figteal,line width=.95pt,dash pattern=on 3.6pt off 2.4pt},
  gluon/.style={draw=figcopper,line width=.85pt,decorate,
    decoration={snake,amplitude=.50mm,segment length=2.6mm,
                pre length=.6mm,post length=.6mm}},
  panel title/.style={anchor=base,text=figink,inner sep=0pt},
  point label/.style={text=figink,inner sep=1pt}
}
\foreach \offset/\panel in {0/a,5.05/b,10.60/c}{
  \begin{scope}[xshift=\offset cm]
    \foreach \i in {1,...,8}
      \coordinate (a\i) at ({112.5-45*(\i-1)}:1.52);
    \draw[octagon] (a1)--(a2)--(a3)--(a4)--(a5)--(a6)--(a7)--(a8)--cycle;
    \def\boxpanel{a}\def\exchangePanel{b}
    \ifx\panel\boxpanel
      \coordinate (y) at (0,0);
      \foreach \i in {1,3,5,7}{
        \draw[null line] (y)--(a\i);
        \fill[figink] (a\i) circle (1.8pt);
        \node[point label] at ($(y)!1.19!(a\i)$) {$x_{\i}$};
      }
      \filldraw[fill=figteal,draw=white,line width=.6pt] (y) circle (2.5pt);
      \node[point label] at ($(y)+(90:.30)$) {$y$};
      \node[panel title] at (0,-2.16) {\textbf{(a)}\enspace Four-mass box cut};
    \else
      \foreach \i/\j in {2/3,4/5,6/7,8/1}{
        \draw[marked edge] (a\i)--(a\j);
        \coordinate (s\i) at ($(a\i)!.21!(a\j)$);
        \coordinate (t\i) at ($(a\i)!.79!(a\j)$);
      }
      \ifx\panel\exchangePanel
        \foreach \i/\j in {2/4,4/6,6/8,8/2}
          \draw[gluon] (t\i)--(s\j);
        \foreach \i in {2,4,6,8}{
          \draw[draw=figcopper,fill=white,line width=.9pt] (s\i) circle (2pt);
          \filldraw[draw=figcopper,fill=figcopper,line width=.7pt] (t\i) circle (2pt);
        }
        \node[point label] at ($(s2)+(55:.30)$) {$s_1$};
        \node[point label] at ($(t2)+(32:.31)$) {$t_1$};
        \node[panel title] at (0,-2.16) {\textbf{(b)}\enspace Four ordered exchanges};
      \else
        \foreach \i/\j in {2/3,4/5,6/7,8/1}
          \coordinate (q\i) at ($(a\i)!.5!(a\j)$);
        \fill[figteal!7!white] (q2)--(q4)--(q6)--(q8)--cycle;
        \foreach \i/\j in {2/4,4/6,6/8,8/2}
          \draw[null line] (q\i)--(q\j);
        \foreach \i/\angle in {2/45,4/-45,6/-135,8/135}{
          \filldraw[fill=figteal,draw=white,line width=.6pt] (q\i) circle (2.45pt);
          \node[point label] at ($(q\i)+(\angle:.31)$) {$q_{\i}$};
        }
        \node[panel title] at (0,-2.16) {\textbf{(c)}\enspace Alternating-edge cut};
      \fi
    \fi
  \end{scope}
}
\draw[->,>=stealth,draw=figink,line width=.85pt] (6.90,0)--(8.73,0)
  node[midway,above=4pt,text=figink] {$s_j=t_j$};
\end{tikzpicture}
\caption{Quadratic cuts of the dual octagon. (a) The four-mass box cut with cusps $x_1,x_3,x_5,x_7$. (b) Four gluon propagators connect ordered insertions $s_j<t_j$ on the even edges. (c) When the two insertions on each edge coincide, the propagator poles require the four points $q_i$ to form a null quadrilateral. Dashed lines denote null separation.}
\label{fig:covers}
\end{figure*}

\emph{Origin of the new square roots.---}%
The four-mass-box cut requires a point null separated from four cusps of the dual octagon [Fig.~\ref{fig:covers}(a)]. For the new cut, let $q_i$ be a variable point on the null line through $x_i$ and $x_{i+1}$, for $i=2,4,6,8$. We impose $(q_i-q_{i+2})^2=0$ cyclically. At generic kinematics, the four equations have two solutions, each defining a null quadrilateral. Choosing the odd edges gives the second quadratic cover.

In momentum-twistor space, $q_i$ is represented by a line $\ell_i=(Z_i,Z_{i-1}+\tau_iZ_{i+1})$, where $\tau_i$ parametrizes the position of $q_i$ along edge $i$. Null separation requires adjacent lines to intersect. Each incidence fixes the next edge coordinate by a M\"obius transformation. Composing four steps gives a return matrix $M=(m_{ab})$, and closure is the fixed-point equation
\begin{gather}
 m_{21}\tau_2^2+(m_{22}-m_{11})\tau_2-m_{12}=0,\nonumber\\
 \Delta_{\rm even}=(\tr M)^2-4\det M.
 \label{eq:new-discriminant}
\end{gather}
The discriminant reproduces Eq.~(3.28) of Ref.~\cite{tropical}. A one-site shift gives $\Delta_{\rm odd}$. Equivalently, the construction seeks a line intersecting four rational lines,
\begin{equation}
 (123)\cap(345),\quad (46),\quad
 (567)\cap(781),\quad (82),
 \label{eq:main-schubert}
\end{equation}
where $(ij)$ and $(ijk)$ denote twistor lines and planes. This is a Schubert problem with two solutions, exchanged by changing the sign of the square root.

Comparing the solutions with rational marks produces the odd letters~\cite{schubert,landauSchubert}. If $u$ is a mark on an edge pencil, the ratio $(\tau_i^+-u)/(\tau_i^--u)$ inverts under sheet exchange (sign flip of square root). Ratios from marks on the four edge pencils and the two Schubert transversals span the nine-dimensional odd-letter space used in the bootstrap. In the chosen logarithmic basis, $R_4$ has support on seven letters on each new cover.

The same cut geometry occurs in the Wilson-loop Feynman graph with four ordered gluon exchanges [Fig.~\ref{fig:covers}(b)], at order $a^4$~\cite{superwl}. Label the four marked edges $i=2j$ by $j=1,\ldots,4$, cyclically. On each edge, two insertions obey $0<s_j<t_j<1$, and a propagator joins $t_j$ to $s_{j+1}$. Suppressing coupling and color factors, the graph is
\begin{align}
 I_{\rm WL}&=\frac{\prod_j\beta_j}{16}
 \int_{0<s_j<t_j<1}
 \frac{\prod_j\mathrm ds_j\,\mathrm dt_j}
      {\prod_j f_j(t_j,s_{j+1})},\nonumber\\
 f_j(t,s)&=1-t+\gamma_j s+\beta_jts,
 \label{eq:ordered-wilson-graph}
\end{align}
where $\beta_j,\gamma_j$ depend on the external kinematics. The edge ordering couples the four rational propagators through their shared integration boundaries. When the two insertions on each marked edge coincide, the propagator poles impose the null-quadrilateral conditions. The cut Jacobian vanishes when the two solutions merge, identifying the discriminant directly in the graph.

Differentiating the ordered integral and taking three residues leaves a rational integrand with a quadratic denominator factor. If its roots are $r_\pm$, integration between the two endpoints produces the odd logarithm
\begin{equation}
 \log\frac{r_-(1-r_+)}{r_+(1-r_-)}
 =\log\frac{\tau_i^-}{\tau_i^+}\equiv\log X_i.
 \label{eq:main-endpoint}
\end{equation}
The four choices of remaining edge give four independent odd logarithms. The marked Schubert construction organizes the full candidate space, and the bootstrap fixes their contribution to the amplitude. Section~\ref{sup:geometry} gives the incidence maps and the boundary calculation.

\emph{Properties of the symbols.---}%
Let $\Pi_{j,s}$ retain words with an odd letter on cover $s$ in slot $j$. In both symbols, every word draws its odd entries from a single quadratic cover. The number of MHV odd letters is $9+9+7+7=32$, with the new roots appearing only through paired odd entries in slots four and five. 

For $s\in\{C,D\}$ the projection $\Pi_{4,s}R_4=\Pi_{5,s}R_4$ factorizes into two weight-four tensors. The left factor $F_s$ depends on just four cross ratios. On the even cover we take
\begin{equation}
 y_j=\frac{x_{i,i+2}^2\,x_{i+3,i+5}^2}{x_{i,i+3}^2\,x_{i+2,i+5}^2},\qquad i=2j,\quad j=1,\ldots,4.
 \label{eq:four-d}
\end{equation}

The allowed weight-four prefixes span the line generated by $F_s$. For $s=C$, the fourth slot of $F_C$ spans the four endpoint directions $[X_i]$ of Eq.~\eqref{eq:main-endpoint}. Reading from the MHV final entry back to slot five gives a second line, generated by $\cT^*F_s$, where $\cT$ transposes the $3\times3$ array of web coordinates. Reversing the order of the last four entries gives
\begin{align}
 R_s^{\rm new}&\equiv\Pi_{4,s}R_4=\Pi_{5,s}R_4=c_sF_s\otimes\rev_4(\cT^*F_s).
 \label{eq:fact}
\end{align}
With $F_s$ normalized as in Eq.~\eqref{eq:Fcompact}, we find $c_C=c_D=\tfrac12$.
Reversal followed by transposition exchanges the factors. Each projection thus has antipodal symmetry at generic kinematics. Related symmetries occur for two-loop MHV amplitudes on the parity-even locus~\cite{liu} and for a four-particle form factor~\cite{antiSelfFF}. The central wedge (on slots $4,5$) of each projection is nonzero. The two projections have disjoint first-entry spans, so integrability fixes both $c_s$ from the part supported on $A_{\rm box}$ (Sec.~\ref{sup:antipode}).

The four-mass sectors $s\in\{A,B\}$ relate MHV and NMHV. At lower loops, the projections $\Pi_{3,s}R_3$ and $\Pi_{3,s}B_2$ have weight-two box prefixes followed by helicity-dependent tails, $T_{{\rm MHV},s}$ and $T_{{\rm NMHV},s}$. At the next loop order,
\begin{align}
 \Pi_{5,s}R_4&=P_s^{(4)}\otimes T_{{\rm MHV},s},\nonumber\\
 \Pi_{5,s}B_3&=P_s^{(4)}\otimes T_{{\rm NMHV},s}.
 \label{eq:common4}
\end{align}
Both amplitudes retain their lower-loop tails while acquiring the same weight-four prefix $P_s^{(4)}$. With the lower-loop normalizations fixed, these prefixes agree coefficient by coefficient on each cover. The comparison retains all 35 NMHV components (Sec.~\ref{sup:rootsectors}).

\emph{Multi-Regge limit.---}%
In eight-point multi-Regge kinematics (MRK), three rapidity-gap variables $\tau_i^{\mathrm{MRK}}$ tend to zero as the outgoing rapidities become strongly ordered at fixed transverse momenta. At $L$ loops, leading and next-to-leading logarithms (LL and NLL) have total degrees $L-1$ and $L-2$ in $\log\tau_i^{\mathrm{MRK}}$, respectively. Regge factorization and Fourier--Mellin representations predict their transverse coefficients~\cite{mrk,mrknll,mrkseven,mrkall,dlz}.

At symbol level, our four-loop MHV remainder and three-loop NMHV gluon components agree completely with Refs.~\cite{mrk,mrknll,mrkseven,mrkall,dlz} across all four contiguous negative-energy regions ($[4,7],[4,6],[5,7],[5,6]$) at LL and real NLL---covering all four one-minus helicities at NMHV LL and $(-+++),(+-++)$ at real NLL---as well as with the three-Reggeon exchange predictions in the zigzag region $\{4,7\}$ (Sec.~\ref{sup:checks}).

\emph{Two-dimensional kinematics.---}%
We also restrict the external momenta to $\mathbb R^{1,1}$, where odd and
even momentum twistors lie on separate projective lines. Writing their
two-component determinants as $\langle ij\rangle$ and $[ij]$, respectively,
the two cross ratios are
$v=\langle13\rangle\langle57\rangle/(\langle17\rangle\langle35\rangle)$
and $w=[24][68]/([28][46])$~\cite{reduced,overlap}. Both new symbols reduce
to the rational alphabet
\begin{equation}
 \{v,1+v,w,1+w,v-w,1-vw\}.
 \label{eq:2d-alphabet}
\end{equation}
The letters $v-w$ and $1-vw$ mix the two variables. Each reduced symbol splits into two integrable sectors on overlapping $A_2$
alphabets. One sector uses $v-w$ and the other uses $1-vw$, with both sharing the four remaining
letters~\cite{overlap}. No word contains both mixing letters.

The limits of individual new-root letters can depend on the path to the two-dimensional locus. All dependence on the transverse deformation cancels in the limit of the complete four-loop MHV symbol. In our reduction the new letters project to zero on the six physical directions.

Let $r_L$ be the reduced MHV remainder. Its four-loop symbol contains mixing
letters only in entries three, four, and five. Let $\Pi_5^{\rm mix}$ retain words with $v-w$ or $1-vw$ in the fifth entry. This projection factorizes as
\begin{equation}
 \Pi_5^{\rm mix}\Sym(r_4)
 =\sum_m G_m\otimes[m]\otimes T_m,
 \label{eq:2d-fifth}
\end{equation}
where $m$ runs over $v-w$ and $1-vw$. The weight-four prefix $G_m$ comes from our reduced three-loop NMHV symbol. The weight-three tail $T_m$ comes from the known three-loop MHV remainder after stripping the box prefix and the mixing letter. For terms with $m$ in slots three and five, both helicities obey a common replacement in slot three of the mixed terms one loop lower,
\begin{equation}
 [m]\mapsto[m]\otimes\bigl(6[u_sv_s]-8[r_s^2]\bigr)\otimes[m],
 \label{eq:replacement}
\end{equation}
where $s=A$ for $m=1-vw$ and $s=B$ for $m=v-w$. In terms of the corresponding box cross ratios $u_s,v_s$, $r_s^2=(1-u_s-v_s)^2-4u_sv_s$ (Sec.~\ref{sup:2d}).

An independent check comes from the near-collinear operator product
expansion of the dual Wilson loop~\cite{nullPolygonOPE,gmsv}. This expansion describes nearly collinear edges through propagating flux-tube excitations, whose perturbative energies generate powers of the collinear logarithm. At fixed $v$ and $w\to0$,
three insertions of the known one-loop flux-tube energy predict the
four-loop MHV coefficient of $\log^3w$. Its symbol agrees with the reduced
amplitude to all powers in $w$. Section~\ref{sup:2d} gives more details.

\emph{Triple-collinear factorization.---}%
We also test simultaneous triple-collinear factorization of the MHV remainder. Take $p_i\to z_iP$ for $i=1,2,3$, with $P^2=0$ and $\sum_{i=1}^{3} z_i=1$, holding $s_{12}/s_{123}$ and $s_{23}/s_{123}$ fixed as $s_{123}\to0$. Factorization predicts~\cite{split,up}
\begin{equation}
 \operatorname{Col}_{123}\Sym(\cR_8^{(4)})
 =\Sym(\cR_{6,\mathrm{hard}}^{(4)})
  +\Sym(\cR_{6,\mathrm{split}}^{(4)}).
 \label{eq:triple-check}
\end{equation}
Both terms are the same hexagon remainder evaluated at different kinematics. The hard cross ratios belong to the reduced process $(P,p_4,\ldots,p_8)$, while the splitting cross ratios are
\begin{align}
 u_{\rm split}&=\frac{s_{12}}{(1-z_3)s_{123}},&
 v_{\rm split}&=\frac{s_{23}}{(1-z_1)s_{123}},\nonumber\\
 w_{\rm split}&=\frac{z_1z_3}{(1-z_1)(1-z_3)}.
 \label{eq:split-crossratios}
\end{align}
We compare with the independent four-loop hexagon symbol~\cite{hexagon4}, rescaling it by $16$ to convert from $a_{\rm ref}=2a$. The tested contractions reproduce both contributions. Omitting either hexagon term gives a nonzero residual. This probes simultaneous three-particle splitting beyond the adjacent two-particle boundaries used in the bootstrap.

\emph{Conclusions.---}%
We have determined the four-loop MHV and three-loop NMHV octagon symbols. A null quadrilateral on alternating edges of the Wilson loop accounts for the two new tropical roots. The entry constraints exclude them from three-loop NMHV and fix each new four-loop MHV projection up to normalization. The two helicities share a weight-four prefix in the four-mass sectors and a common replacement rule in two dimensions. The four-loop NMHV octagon offers a natural next test. At weight eight, do integrability and the NMHV entry conditions still exclude the two alternating-edge roots? If either root is allowed, does it occur in the physical symbol, and does the corresponding projection exhibit the antipodal symmetry found here for MHV? It also remains to be seen whether the common four-mass prefix persists at higher loop orders or multiplicities.

\textbf{Acknowledgement.} We thank Marcus Spradlin, Yichao Tang, Anastasia Volovich, and Chi Zhang for helpful discussions. Q.C. is supported by the Westlake Fellows Program at Westlake University. H.S is supported by the National Natural Science Foundation of China (Grant
Nos. 12225510 and 12247103) and by the New Cornerstone Science Foundation. GPT-6 Astra assisted with calculations, checks, and manuscript preparation. The authors take full responsibility for the scientific content.

\emph{Data availability.---}%
The exact rational symbol data supporting this work are openly available on Zenodo~\cite{dataset}. The archive (\texttt{octagon-symbols-R8-B8.tar.zst}) contains the four-dimensional MHV remainders $\cR_8^{(2,3,4)}$ and NMHV ratio superamplitudes $\cB_8^{(1,2,3)}$ stored on a shared integrable prefix/suffix basis (with $\cB_8^{(3)}$ encoded by four $D_8$-orbit seeds and exact group-algebra coefficients for all $35$ independent five-brackets), the complete $\mathbb{R}^{1,1}$ MHV and NMHV symbols, the unified $312$-letter alphabet in Wolfram Language and JSON formats.

\bibliographystyle{apsrev4-2}
\bibliography{references}

\AddToHookNext{shipout/after}{\setcounter{page}{0}\gdef\thepage{S\arabic{page}}}
\onecolumngrid
\clearpage
\setcounter{secnumdepth}{2}
\setcounter{section}{0}\renewcommand{\thesection}{S\arabic{section}}
\setcounter{subsection}{0}\renewcommand{\thesubsection}{\thesection.\arabic{subsection}}
\setcounter{equation}{0}\renewcommand{\theequation}{S\arabic{equation}}
\setcounter{table}{0}\renewcommand{\thetable}{S\arabic{table}}
\renewcommand{\theHsection}{supp.\arabic{section}}
\renewcommand{\theHsubsection}{supp.\arabic{section}.\arabic{subsection}}
\renewcommand{\theHequation}{supp.\arabic{equation}}
\renewcommand{\theHtable}{supp.\arabic{table}}
\hypertarget{octagon-supplement}{}

\pdfbookmark[0]{Supplemental Material}{supplement}
\makeatletter
\let\p@subsection\@empty
\makeatother

\begin{center}
 {\large\bfseries Supplemental Material}\\[.4em]
 {\large\papertitle}
\end{center}

\section{Conventions, normalization and algebraic sectors}\label{sup:generic}
This section gives our alphabet and endpoint conditions, the normalization of both amplitudes and the structure of their algebraic sectors.

We use momentum twistors~\cite{hodges} $Z_i\in\mathbb C^4\setminus\{0\}$ ($i=1,\ldots,8$) as homogeneous coordinates on $\mathbb{CP}^3$ and write
\begin{equation}
 \br{ijkl}=\det(Z_i,Z_j,Z_k,Z_l),\qquad
 x^{\mu}_i\longleftrightarrow (Z_{i-1}Z_i),
\end{equation}
where $x^{\mu}_i$ is the coordinate of the $i$th cusp and $p^{\mu}_i=x^{\mu}_{i+1}-x^{\mu}_i$. The generators of $D_8\times\mathbb Z_2$ act on the alphabet by
\begin{equation}
    \begin{aligned}
        \text{cyclic }\cyc:&\, \cyc\, Z_{i}=Z_{i+1}, \quad Z_{i+8}=-Z_{i}, \\
        \text{reflection }\refl:&\, \refl\, Z_i=Z_{9-i}, \\
        \text{parity }\parop:&\, Z_i^{\alpha}\mapsto W_{i,\alpha}=\epsilon_{\alpha\beta\gamma\delta}Z_{i-1}^\beta Z_i^\gamma Z_{i+1}^\delta.
    \end{aligned}
\end{equation}
The MHV octagon is invariant under all three operations. In the NMHV superamplitude dihedral transformations mix components, while parity maps NMHV to N$^3$MHV.
\subsection{Alphabet and parameterization}\label{sup:letters}
\paragraph{The alphabet candidates.}The homogeneous rational polynomials form the dihedrally closed set of Ref.~\cite{tropical},
\begin{equation}\label{eq:hom}
 \cH_{280}=\{\br{ijkl}:1\leq i<j<k<l\leq8\}
 \cup\{gQ_j:g\in D_8\}\cup\{gC_k:g\in D_8\},
\end{equation}
where we only count distinct images under $g$ once up to sign. There are $\binom84=70$ Pl\"uckers (eight frozen and 62 non-frozen), 15 cyclic orbits of quadratics $Q_j$ ($15{\times}8{=}120$) and 13 of cubics $C_k$ ($1\times2{+}2\times4{+}10\times8{=}90$). Removing the eight independent twistor weights under $Z_i\to t_iZ_i$ leaves a 272-dimensional space $\cV_{\rm rat}^{272}$ of dual conformal logarithms.

Table~\ref{tab:seeds-summary} gives 24 seeds for this space. For seed $k$, $a_{k,j}$ denotes the $j$th distinct ratio up to sign in the order $1,\cyc,\ldots,\cyc^7,\refl,\cyc\refl,\ldots,\cyc^7\refl$. For each seed we retain the first $N$ ratios, with $N$ given in the table.
\begin{table}[htbp]
\centering\small
\setlength{\tabcolsep}{3.5pt}
\renewcommand{\arraystretch}{1.42}
\begin{tabular}{@{}c c c@{\quad}c c c@{\quad}c c c@{}}
\toprule
Seed & Formula & $N$ & Seed & Formula &$N$ & Seed & Formula & $N$  \\
\midrule
$a_{1,1}$ & $\dfrac{\bl{\br{1245}}\bl{\br{2356}}}{\bl{\br{1256}}\br{2345}}$ & 8 &
$a_{9,1}$ & $\dfrac{\bl{Q_5}}{\br{1234}\br{5678}}$ & 8 &
$a_{17,1}$ & $\dfrac{\bl{C_2}}{\br{1234}\bl{\br{1256}}\br{5678}}$ & 8 \\[5pt]
$a_{2,1}$ & $\dfrac{\bl{\br{1256}}\bl{\br{2367}}}{\bl{\br{1267}}\bl{\br{2356}}}$ & 4 &
$a_{10,1}$ & $\dfrac{\bl{Q_6}}{\bl{\br{1236}}\br{4567}}$ & 16 &
$a_{18,1}$ & $\dfrac{\bl{C_4}}{\br{1234}\bl{\br{1257}}\br{5678}}$ & 16 \\[5pt]
$a_{3,1}$ & $\dfrac{\br{1234}\bl{\br{2367}}}{\bl{\br{1237}}\bl{\br{2346}}}$ & 8 &
$a_{11,1}$ & $\dfrac{\bl{Q_8}}{\br{1234}\br{4567}}$ & 8 &
$a_{19,1}$ & $\dfrac{\bl{C_7}}{\br{1234}\bl{\br{1568}}\br{4567}}$ & 8 \\[5pt]
$a_{4,1}$ & $\dfrac{\bl{\br{1236}}\br{2345}}{\bl{\br{1235}}\bl{\br{2346}}}$ & 16 &
$a_{12,1}$ & $\dfrac{\bl{Q_2}}{\br{1234}\bl{\br{1567}}}$ & 16 &
$a_{20,1}$ & $\dfrac{\bl{C_1}}{\br{1234}\bl{\br{1357}}\br{5678}}$ & 2 \\[5pt]
$a_{5,1}$ & $\dfrac{\br{1234}\bl{\br{1268}}}{\br{1238}\bl{\br{1246}}}$ & 16 &
$a_{13,1}$ & $\dfrac{\bl{Q_7}}{\bl{\br{1245}}\br{1678}}$ & 16 &
$a_{21,1}$ & $\dfrac{\bl{C_9}}{\br{1234}\bl{\br{1237}}\br{5678}}$ & 16 \\[5pt]
$a_{6,1}$ & $\dfrac{\br{1234}\br{1278}}{\br{1238}\bl{\br{1247}}}$ & 8 &
$a_{14,1}$ & $\dfrac{\bl{Q_9}}{\br{1234}\br{1678}}$ & 8 &
$a_{22,1}$ & $\dfrac{\bl{C_{10}}}{\br{1234}\bl{\br{1267}}\br{5678}}$ & 16 \\[5pt]
$a_{7,1}$ & $\dfrac{\br{1278}\bl{\br{1357}}}{\bl{\br{1237}}\bl{\br{1578}}}$ & 2 &
$a_{15,1}$ & $\dfrac{\bl{Q_{14}}}{\bl{\br{1235}}\br{1678}}$ & 16 &
$a_{23,1}$ & $\dfrac{\bl{C_6}}{\br{1234}\bl{\br{1267}}\br{5678}}$ & 8 \\[5pt]
$a_{8,1}$ & $\dfrac{\bl{Q_3}}{\bl{\br{1235}}\br{4567}}$ & 16 &
$a_{16,1}$ & $\dfrac{\bl{Q_1}}{\bl{\br{1237}}\br{4567}}$ & 16 &
$a_{24,1}$ & $\dfrac{\bl{C_8}}{\br{1234}\bl{\br{1568}}\br{4567}}$ & 16 \\
\bottomrule
\end{tabular}
\caption{All 24 $D_8=\langle\cyc,\refl\rangle$ rational seeds spanning $\cV_{\rm rat}^{272}$ ($62+120+90=272$ letters), listed in three columns (Pl\"ucker $a_{1,1}\text{--}a_{7,1}$, quadratic $a_{8,1}\text{--}a_{16,1}$, and cubic $a_{17,1}\text{--}a_{24,1}$). \bl{Blue} marks non-frozen singularity factors and black marks frozen Pl\"ucker brackets. $N$ counts the basis elements retained for each seed. For $k=7,19,20,23$ the full $D_8$ orbits of the ratios have lengths $16,16,8,16$, respectively.}\label{tab:seeds-summary}
\end{table}

The $Q_i$ and $C_i$ appearing in Table~\ref{tab:seeds-summary} are defined by
\begin{gather}
\begin{aligned}
Q_1&=\br{7(61)(23)(45)}, & Q_2&=\br{1(23)(45)(67)}, & Q_3&=\br{5(12)(34)(67)}, \\
Q_5&=\br{45(123)\cap(678)}, & Q_6&=\br{6(12)(57)(34)}, & Q_7&=\br{1(24)(56)(78)}, \\
Q_8&=\br{4(12)(67)(35)}, & Q_9&=\br{1(23)(46)(78)}, & Q_{14}&=\br{1(82)(35)(67)},
\end{aligned}\notag\\[2pt]
\begin{aligned}
C_1&=\br{15,(23)\cap(178),(34)\cap(567)}, & C_2&=\br{15,(23)\cap(456),(28)\cap(167)}, \\
C_4&=\br{15,(23)\cap(178),(24)\cap(567)}, & C_6&=\br{16,(23)\cap(178),(24)\cap(567)}, \\
C_7&=\br{15,(24)\cap(168),(34)\cap(567)}, & C_8&=\br{78,(12)\cap(456),(56)\cap(134)}, \\
C_9&=\br{45,(67)\cap(123),(23)\cap(178)}, & C_{10}&=\br{34,(56)\cap(127),(12)\cap(678)},
\end{aligned}
\end{gather}
where
\begin{equation}\label{eq:int-8lbl}
\begin{aligned}
 &\br{a(bc)(de)(fg)}:=\br{abde}\br{acfg}-\br{acde}\br{abfg},\quad  \br{ab(cde)\cap(fgh)}:=\br{acde}\br{bfgh}-\br{bcde}\br{afgh},\\
 &\br{xy,(ab)\cap(cde),(fg)\cap(hij)}
 :=\br{xyaf}\br{bcde}\br{ghij}{-}\br{xyag}\br{bcde}\br{fhij}{-}\br{xybf}\br{acde}\br{ghij}{+}\br{xybg}\br{acde}\br{fhij}.
\end{aligned}
\end{equation}
The four normalized roots $r_s$ of Eq.~\eqref{eq:alphabet-odd} come in two pairs. For the four-mass boxes, $\Delta_A=\Delta_{1357}$ and $\Delta_B=\Delta_{2468}$, with
\begin{equation}
    \begin{aligned}
         u_A&=\frac{\br{1238}\br{4567}}{\bl{\br{1458}}\bl{\br{2367}}}, \quad
 v_A=\frac{\br{1678}\br{2345}}{\bl{\br{1458}}\bl{\br{2367}}},\quad
 T_A:=1-u_A-v_A,\\
 r_A&=\sqrt{\Delta_{1357}}=\sqrt{T_A^2-4u_Av_A},\quad
 r_B=\cyc\,r_A=\sqrt{\Delta_{2468}}.
 \end{aligned}
\end{equation}
Following Ref.~\cite{mhv3}, define the Galois-odd ratio
\begin{equation}\label{eq:chi}
     \chi_A(m)=\frac{1+u_A-v_A-2m+r_A}{1+u_A-v_A-2m-r_A},
\end{equation}
The nine odd letters for $r_A$ are
\begin{equation}
\begin{aligned}
    \ell_{A,2k+1}&=\cyc^{2k}\chi_A(m_1^{\rm box}), \ell_{A,2k+2}=\cyc^{2k}\chi_A(m_2^{\rm box})\quad (k=0,1,2,3),\quad\ell_{A,9}=\frac{\chi_A(0)}{\chi_A(1)}=\frac{T_A+r_A}{T_A-r_A}, \\
     m_1^{\rm box}&=\frac{\br{4567}\bl{\br{1258}}}{\bl{\br{2567}}\bl{\br{1458}}},\qquad
 m_2^{\rm box}=\frac{\br{4567}\bl{\br{1358}}}{\bl{\br{3567}}\bl{\br{1458}}}.
 \end{aligned}
\end{equation}
Here $m_1^{\rm box},m_2^{\rm box}$ denote box marks. The nine letters for $r_B$ are $\ell_{B,j}=\cyc\,\ell_{A,j}$, $j=1,\ldots,9$. The values of $\chi_A$ at $0,1,m_1^{\rm box},m_2^{\rm box}$ and their cyclic images generate all 18 box letters~\cite{schubert}.

For the alternating-edge covers $C,D$, the cross ratios $y_j$ of Eq.~\eqref{eq:four-d} give
\begin{equation}\label{eq:rcrd}
    \begin{aligned}
        y_1&:=\frac{\br{1234}\br{4567}}{\bl{\br{1245}}\bl{\br{3467}}},\quad
 y_k:=\cyc^{2(k-1)}y_1\,\,(k=2,3,4),\,\, T_C:=(1{-}y_1)(1{-}y_3)+(1{-}y_2)(1{-}y_4)-1. \\
  r_C&:=\sqrt{T_C^2-4\,y_1 y_2 y_3 y_4}=\frac{\sqrt{\Delta_{\rm even}}}{\bl{\br{1245}}\bl{\br{3467}}\bl{\br{1568}}\bl{\br{2378}}},\quad r_D:=\cyc\,r_C=\refl\,r_C=\frac{\sqrt{\Delta_{\rm odd}}}{\bl{\br{2356}}\bl{\br{4578}}\bl{\br{1267}}\bl{\br{1348}}},
    \end{aligned}
\end{equation}
Here $\Delta_C=r_C^2$ and $\Delta_D=r_D^2$ are the normalized discriminants. The homogeneous discriminants $\Delta_{\rm even}$ and $\Delta_{\rm odd}$ are defined in Eq.~\eqref{eq:new-discriminant} and its cyclic image.
Similarly, we introduce the Galois-odd ratio function and four marked points $(0,\mu,\tilde\mu,\infty)$ by
\begin{equation}\label{eq:chiC}
\begin{aligned}
     \chi_C(m)&:=\frac{S_2-2(1-y_2-y_3)m+r_C}{S_2-2(1-y_2-y_3)m-r_C},\qquad S_2:=(1{-}y_1)(1{-}y_3)+(1{-}y_2)(1{+}y_4)-1. \\
     \mu&:=\frac{\br{2345}\bl{\br{1246}}}{\bl{\br{1245}}\bl{\br{2346}}},\quad  \tilde\mu:=\parop(\mu)=1-\frac{\bl{\br{1235}}\br{4567}}{\bl{\br{1245}}\bl{\br{3567}}}=\frac{\bl{Q_3}}{\bl{\br{1245}}\bl{\br{3567}}}.
    \end{aligned}
\end{equation}
Our ordered basis for the odd letters on $r_C$ is
\begin{equation}\label{eq:wlists}
\begin{aligned}
 \ell_{C,k}=\cyc^{2k-2}\chi_C(0)\quad (k=1,2,3,4),\quad\ell_{C,k}=\frac{\chi_C(\mu)}{\cyc^{2(k-4)}\chi_C(\mu)}\quad (k=5,6,7),\quad \ell_{C,8}=\chi_{C}(\mu),\quad \ell_{C,9}=\chi_{C}(\tilde\mu).
\end{aligned}
\end{equation}
For $r_D$ we take $\ell_{D,j}=\cyc\,\ell_{C,j}$ ($1\le j\le 9$).  We fix a common sheet for all letters on a given cover. Section~\ref{sup:geometry} expresses the two lists in terms of the Schubert solutions. The interesting thing is that $\ell_{C/D,8}$ and $\ell_{C/D,9}$ have not appeared in the final result for the four-loop MHV octagon amplitude.

The 272 rational directions we used are exactly those of the smallest fan in Table~1 of Ref.~\cite{tropical}. However, the smallest fan contains only two limit rays, which only generate two four-mass-box type square roots and are not enough to bootstrap the four-loop MHV octagons. We find that the minimal way to generate four limit rays in the fan is introducing two additional minors $\langle 1356\rangle$ and $\langle 2468\rangle$ to the tropical input set $\mathcal{S}$. Such a minimal modification has two benefits. The first is that if we only keep the $D_8$ invariant subset of the rational directions generated, it remains the same 272 as the smallest fan. The second is that it also generates the two additional alternating-edge square roots and corresponding algebraic letters without introducing the larger fan in Table~1 of Ref.~\cite{tropical}. More importantly, this is aligned with what has been discovered in the cluster algebra of four-point form factors~\cite{He:2026kdq} and motivates a conjecture of the correspondence between the analytic structure of the alphabet of $2n$-gon amplitudes and $n$-point form factors.

\paragraph{The positive-web parameterization.}We provide the parameterization used for momentum twistors. There are 9 independent kinematic variables for the octagon. We set $Z_1=(1,0,0,0)$, $Z_2=(0,1,0,0)$, $Z_3=(0,0,1,0)$, $Z_4=(0,0,0,1)$. We use the lower-triangular positive web step matrix~\cite{SW05,Postnikov06}
\begin{equation}
  W(a,b,c)=\begin{pmatrix}
  1 & 0 & 0 & 0\\
  1 & a & 0 & 0\\
  1 & a & ab & 0\\
  1 & a & ab & abc
  \end{pmatrix}.
\end{equation}
The remaining four twistors are given by
\begin{equation}
    Z_{5+m}=\bigl(-(\tilde v_{5+m})_4,\,(\tilde v_{5+m})_3,\,-(\tilde v_{5+m})_2,\,(\tilde v_{5+m})_1\bigr),\quad m=0,1,2,3.
\end{equation}
Here $\tilde v_5=(1,1,1,1)^T$ and $\tilde v_{5+m}=W(x_1,x_2,x_3)\cdots W(x_{3m-2},x_{3m-1},x_{3m})\tilde v_5$ ($m=1,2,3$). $x_i$ here should be distinguished from the dual coordinate $x_i^{\mu}$. Under this parameterization, eight anchor brackets are $+1$,
\begin{equation}\label{eq:anchors}
 (G_1,\ldots,G_8)=(\br{1234},\bl{\br{1235}},\bl{\br{1236}},\bl{\br{1237}},\br{1238},\bl{\br{1245}},\bl{\br{1345}},\br{2345}).
\end{equation}
The weight matrices of the eight anchors and of the eight frozen brackets have ranks eight and five, respectively. The anchors allow us to normalize the brackets to dual conformally invariant (DCI) ratios. The resulting rational alphabet consists of the nine monomials $x_1,\ldots,x_9$ and 263 polynomials in these variables. These are used in our bootstrap program and we find that the results represented with this basis have a more compact size. 

\paragraph{The statistics of symbol results.}For $s\in\{C,D\}$, the four-loop MHV remainder symbol $R_4$ omits the letters $a_{24,i}$, $r_s$, $\ell_{s,8}$ and $\ell_{s,9}$, a total of $16+2+4=22$. The BDS-normalized NMHV symbol $B_3$ omits $a_{23,i}$, $a_{24,j}$, $r_s$ and all nine $\ell_{s,k}$ on each of these covers, a total of $8+16+2+18=44$. Tables~\ref{tab:slot-stats-mhv} and~\ref{tab:slot-stats-nmhv} give the support in each slot.
\begin{table}[htbp]
\centering\small
\setlength{\tabcolsep}{5pt}
\begin{tabular}{@{}l r r r r r r r r r@{}}
\toprule
Letter class (avail.) & Slot 1 & Slot 2 & Slot 3 & Slot 4 & Slot 5 & Slot 6 & Slot 7 & Slot 8 & Union \\
\midrule
Pl\"ucker (62) & 12 & 36 & 60 & 60 & 62 & 62 & 60 & 36 & 62 \\
Quadratic (120) & 0 & 24 & 64 & 96 & 120 & 104 & 32 & 0 & 120 \\
Cubic (90) & 0 & 0 & 16 & 48 & 58 & 26 & 0 & 0 & 74 \\
Roots $A,B$ (2) & 0 & 0 & 2 & 2 & 0 & 0 & 0 & 0 & 2 \\
Roots $C,D$ (2) & 0 & 0 & 0 & 0 & 0 & 0 & 0 & 0 & 0 \\
Odd $A,B$ (18) & 0 & 10 & 18 & 18 & 18 & 0 & 0 & 0 & 18 \\
Odd $C,D$ (18) & 0 & 0 & 0 & 8 & 14 & 0 & 0 & 0 & 14 \\
\midrule
Total (312) & 12 & 70 & 160 & 232 & 272 & 192 & 92 & 36 & 290 \\
\bottomrule
\end{tabular}
\caption{Per-slot appearance statistics of the 312 candidate letters in the four-loop MHV remainder $R_4$ in the basis defined in this section. Each letter is counted once per slot regardless of the combinations in which it occurs.}\label{tab:slot-stats-mhv}
\end{table}

\begin{table}[htbp]
\centering\small
\setlength{\tabcolsep}{6pt}
\begin{tabular}{@{}l r r r r r r r@{}}
\toprule
Letter class (avail.) & Slot 1 & Slot 2 & Slot 3 & Slot 4 & Slot 5 & Slot 6 & Union \\
\midrule
Pl\"ucker (62) & 12 & 36 & 60 & 60 & 62 & 62 & 62 \\
Quadratic (120) & 0 & 24 & 64 & 96 & 120 & 104 & 120 \\
Cubic (90) & 0 & 0 & 16 & 48 & 50 & 0 & 66 \\
Roots $A,B$ (2) & 0 & 0 & 2 & 2 & 0 & 0 & 2 \\
Roots $C,D$ (2) & 0 & 0 & 0 & 0 & 0 & 0 & 0 \\
Odd $A,B$ (18) & 0 & 10 & 18 & 18 & 18 & 0 & 18 \\
Odd $C,D$ (18) & 0 & 0 & 0 & 0 & 0 & 0 & 0 \\
\midrule
Total (312) & 12 & 70 & 160 & 224 & 250 & 166 & 268 \\
\bottomrule
\end{tabular}
\caption{Per-slot appearance statistics of the 312 candidate letters in the three-loop BDS-normalized NMHV superamplitude $B_3$ (union across all $35$ independent $R$-invariant components) in the basis defined in this section. The appearance does not count independent combinations.}\label{tab:slot-stats-nmhv}
\end{table}

\subsection{Normalization and bootstrap conditions}\label{sup:nmhv-components}

The BDS factor $M_8^{\rm BDS}$ depends on the multi-particle invariants $x_{i,i+3}^2$ and $x_{i,i+4}^2$. The MHV remainder $\cR_8$ and the BDS-normalized NMHV component $\cB_8$ in Eq.~\eqref{eq:BDS} violate the extended Steinmann relations, and $\cB_8^{(L)}$ violates final-entry $\bar Q$ cluster adjacency. We use the minimal infrared factor $M_8^{\rm min}=M_8^{\rm BDS}\exp(-\Gamma_{\rm cusp}\mathcal E_1/4)$~\cite{es}, where $\mathcal E_1=\mathcal E_{8,\rm MHV}^{(1)}$ is the one-loop MHV function and $\Gamma_{\rm cusp}(a)=4a-8\zeta_2 a^2+\mathcal O(a^3)$ in the coupling convention of the main text. The minimally normalized amplitudes are
\begin{equation}\label{eq:E8-def}
\begin{aligned}
\mathcal E_{8,\rm MHV}&:=\frac{\mathcal A_{8,\rm MHV}}{\mathcal A_{8,\rm MHV}^{\rm tree}\,M_8^{\rm min}}
 =\exp\!\Bigl(\frac{\Gamma_{\rm cusp}(a)}{4}\,\mathcal E_1+\cR_8\Bigr)
 =1+\sum_{L\ge 1}a^L\mathcal E_{8,\rm MHV}^{(L)},\\
\mathcal E_{8,\rm NMHV}&:=\frac{\mathcal A_{8,\rm NMHV}}{\mathcal A_{8,\rm MHV}^{\rm tree}\,M_8^{\rm min}}
 =\exp\!\Bigl(\frac{\Gamma_{\rm cusp}(a)}{4}\,\mathcal E_1\Bigr)\,\cB_8
 =\cB_8^{(0)}+\sum_{L\ge 1}a^L\mathcal E_{8,\rm NMHV}^{(L)}.
\end{aligned}
\end{equation}
Both amplitudes obey the extended Steinmann relations, and $\mathcal E_{8,\rm NMHV}$ satisfies final-entry $\bar Q$ cluster adjacency. We write $E_L=\Sym(\mathcal E_{8,\rm MHV}^{(L)})$ and $E_{{\rm NMHV},L}=\Sym(\mathcal E_{8,\rm NMHV}^{(L)})$, with $\Sym$ acting on the scalar coefficients. At symbol level only the leading term $\Gamma_{\rm cusp}/4\to a$ contributes. Expanding Eq.~\eqref{eq:E8-def} gives $R_L=E_L-N_L$ and $B_L=E_{{\rm NMHV},L}-C^{(L)}$, as in Eq.~\eqref{eq:mhvnorm}. For $E_1=\Sym(\mathcal E_1)$ we find
\begin{equation}\label{eq:E1-symbol}
\begin{aligned}
E_1
 =\sum_{i=1}^{8}\Biggl[
  &-a_{1,i-2}\otimes\bigl(\bl{\br{i{-}2,i{-}1,i,i{+}2}}\bl{\br{i{-}1,i{+}1,i{+}2,i{+}3}}\bigr)-\frac{1}{2}\,a_{2,i-2}\otimes\bigl(\bl{\br{i{-}2,i{-}1,i,i{+}3}}\bl{\br{i{-}1,i{+}2,i{+}3,i{+}4}}\bigr)\\
  &+\frac{X_{i-1,i+2}\,X_{i,i+3}}{X_{i-1,i+1}\,X_{i+1,i+3}}\otimes\br{i{-}1,i,i{+}1,i{+}2}
   +\frac{X_{i-1,i+1}^2}{X_{i-2,i}\,X_{i,i+2}}\otimes I_i
 \Biggr],
\end{aligned}
\end{equation}
where $I_i=\langle i{-}1,i,I_{\infty}\rangle$ with $I_{\infty}$ the infinity twistor and $X_{a,b}=\langle a{-}1 a b{-}1 b\rangle/(I_aI_b)$. In this equation we suppress the brackets $[\cdot]$ around symbol entries. The second index of $a_{1,j}$ is cyclic modulo eight and that of $a_{2,j}$ modulo four. Minimal normalization introduces 16 auxiliary logarithms through $E_1$, those of the eight anchors $G_1,\ldots,G_8$ and the eight $I_1,\ldots,I_8$.

\paragraph{The first-entry space.} For $R_L$ and $B_L$ the twelve first-entry letters $a_{1,j}$ ($1\le j\le8$) and $a_{2,j}$ ($1\le j\le4$) are DCI ratios built from $\br{i{-}1,i,j{-}1,j}$. For $E_L$ and $E_{{\rm NMHV},L}$ seven independent non-DCI logarithms enlarge this space to dimension 19.

\paragraph{The last-entry space.} For $R_L$ the final-entry space $\mathcal{L}$ consists of the invariant combinations of the 32 distinct brackets containing a cyclically consecutive triple $\langle i{-}1,i,i{+}1,j\rangle$. Their weight matrix has rank eight, so after normalization to DCI ratios, $\dim \mathcal{L}=24$. They involve 24 independent combinations of the 36 letters $a_{k,j}$ with $1\le k\le4$ defined in Table~\ref{tab:seeds-summary}. This space is enlarged to 31 by 7 auxiliary non-DCI letters for $E_L$. The last-entry space of $E_{{\rm NMHV},L}$ is constrained by the $\bar{Q}$ equations. We follow the derivation in Refs.~\cite{ward,nmhvall} and give the adjacency conditions for the last entry in Table~\ref{tab:nmhv-616-aij}. Following Ref.~\cite{adjBeyondMHV}, we write $\mathrm{hns}_{\bar Q}[\mathcal{Y}]$ for the homogeneous neighbour set of each of the 56 $R$-invariants $\mathcal{Y}$ ($35$ of which are independent). The three DCI cross ratios of purely frozen brackets are defined by
\begin{equation}\label{eq:f123-frozen}
 f_1=\frac{\br{1234}\br{5678}}{\br{1278}\br{3456}},\qquad
 f_2=\frac{\br{2345}\br{1678}}{\br{1238}\br{4567}},\qquad
 f_3=\frac{\br{1234}\br{5678}}{\br{2345}\br{1678}}.
\end{equation}
\begin{table}[htbp]
\centering\scriptsize
\setlength{\tabcolsep}{4pt}
\renewcommand{\arraystretch}{1.35}
\begin{tabular}{@{}cc@{}}
\toprule
$\mathcal{Y}$ (dim) & Active DCI basis of $\mathrm{hns}_{\bar Q}[\mathcal{Y}]$ (plus universal frozen $f_1,f_2,f_3$ of~\eqref{eq:f123-frozen}) \\
\midrule
$[12345]$ (17) &
$a_{4,3}$, $a_{4,4}$, $a_{4,11}$, $a_{4,12}$, $a_{8,1}$, $a_{8,14}$, $a_{9,1}$, $a_{9,6}$, $\frac{\br{1234}\bl{\br{1258}}}{\br{1238}\bl{\br{1245}}}$, $\frac{\bl{\br{1235}}\bl{\br{1268}}}{\bl{\br{1236}}\bl{\br{1258}}}$, $\frac{\br{1238}\bl{\br{1456}}}{\bl{\br{1268}}\bl{\br{1345}}}$, $\frac{\br{1234}\bl{\br{1567}}}{\bl{\br{1237}}\bl{\br{1456}}}$, $\frac{\br{1234}\bl{\br{1578}}}{\br{1278}\bl{\br{1345}}}$, $\frac{\bl{\br{1236}}\bl{\br{3458}}}{\br{1238}\br{3456}}$. \\
\addlinespace[3pt]
$[12346]$ (13) &
$a_{4,4}$, $a_{4,12}$, $a_{5,1}$, $a_{6,3}$, $a_{10,1}$, $a_{12,6}$, $a_{14,1}$, $\frac{\br{1234}\bl{\br{1567}}}{\bl{\br{1237}}\bl{\br{1456}}}$, $\frac{\bl{\br{1456}}\bl{\br{2346}}}{\bl{\br{1246}}\br{3456}}$, $\frac{\bl{\br{1567}}\bl{\br{4678}}}{\br{1678}\br{4567}}$. \\
\addlinespace[3pt]
$[12347]$ (13) &
$a_{4,2}$, $a_{4,10}$, $a_{5,13}$, $a_{6,1}$, $a_{10,13}$, $a_{12,16}$, $a_{14,4}$, $\frac{\bl{\br{1237}}\bl{\br{1478}}}{\br{1278}\bl{\br{1347}}}$, $\frac{\bl{\br{1578}}\bl{\br{2346}}}{\br{1678}\br{2345}}$, $\frac{\bl{\br{1237}}\br{4567}}{\bl{\br{1567}}\bl{\br{2347}}}$. \\
\addlinespace[3pt]
$[12356]$ (12) &
$a_{3,8}$, $a_{4,12}$, $a_{5,15}$, $a_{8,5}$, $a_{13,15}$, $\frac{\bl{\br{1235}}\br{1678}}{\br{1238}\bl{\br{1567}}}$, $\frac{\bl{\br{1237}}\bl{\br{1456}}}{\br{1234}\bl{\br{1567}}}$, $\frac{\br{1234}\bl{\br{2356}}}{\bl{\br{1236}}\br{2345}}$, $\frac{\bl{\br{1256}}\bl{\br{3567}}}{\bl{\br{1567}}\bl{\br{2356}}}$. \\
\addlinespace[3pt]
$[12357]$ (11) &
$a_{5,2}$, $a_{5,11}$, $a_{7,1}$, $a_{15,5}$, $a_{15,16}$, $\frac{\bl{\br{1235}}\br{1678}}{\br{1238}\bl{\br{1567}}}$, $\frac{\bl{\br{1235}}\bl{\br{3457}}}{\bl{\br{1357}}\br{2345}}$, $\frac{\bl{\br{1257}}\bl{\br{3567}}}{\bl{\br{1567}}\bl{\br{2357}}}$. \\
\addlinespace[3pt]
$[12367]$ (13) &
$a_{3,1}$, $a_{4,1}$, $a_{4,9}$, $a_{5,6}$, $a_{8,16}$, $a_{13,6}$, $\frac{\bl{\br{1236}}\br{1278}}{\br{1238}\bl{\br{1267}}}$, $\frac{\bl{\br{1237}}\br{1678}}{\br{1278}\bl{\br{1367}}}$, $\frac{\br{1238}\bl{\br{1567}}}{\bl{\br{1235}}\br{1678}}$, $\frac{\bl{\br{1567}}\bl{\br{3678}}}{\br{1678}\bl{\br{3567}}}$. \\
\addlinespace[3pt]
$[12457]$ (11) &
$a_{6,1}a_{6,4}^{-1}$, $a_{11,4}a_{6,4}$, $\frac{\br{1234}\bl{\br{1257}}}{\bl{\br{1237}}\bl{\br{1245}}}$, $\frac{\br{1234}\br{1278}}{\bl{\br{1237}}\bl{\br{1248}}}$, $\frac{\bl{\br{1247}}\bl{\br{1578}}}{\br{1278}\bl{\br{1457}}}$, $\frac{\bl{\br{1245}}\bl{\br{3457}}}{\bl{\br{1457}}\br{2345}}$, $\frac{\bl{\br{1245}}\br{4567}}{\bl{\br{1457}}\bl{\br{2456}}}$, $\frac{\bl{\br{1257}}\br{4567}}{\bl{\br{1567}}\bl{\br{2457}}}$. \\
\bottomrule
\end{tabular}
\caption{Minimal factored DCI basis of $\mathrm{hns}_{\bar Q}[\mathcal{Y}]$ across the seven cyclic seed classes ($8\times 90=720$ cyclic generators $\to 616$-dimensional space $V_{616}$ modulo the 21 six-term identities and 224 $\bar Q$-kernel relations). The space $V_{616}\subset \spn\{\mathcal Y_I\}_{I=1}^{35}\otimes\cV_{\rm rat}^{272}$ is the exact DCI $\bar Q$ final-entry space of $E_{{\rm NMHV},L}=B_L+C^{(L)}$. The 7 non-DCI last-entry directions of $E_1$ reside solely in $C^{(L)}$ and $B_L$ is free of them. Every orbit includes the three universal pure-frozen DCI ratios $f_1,f_2,f_3$ of~\eqref{eq:f123-frozen}. We keep some cross ratios in four-bracket form for simplicity because they are complicated if written by $a_{i,j}$.}\label{tab:nmhv-616-aij}
\end{table}

For $4\nmid n$, final-entry cluster adjacency has been proved at all loops for BDS-like normalized NMHV amplitudes~\cite{Hsu2026sjg}. At eight points we use minimal normalization.

\paragraph{Integrability, extended Steinmann and normalization matching.}Although the minimally normalized symbols $E_L$ and $E_{{\rm NMHV},L}$ contain 16 auxiliary letters, all these auxiliary letters are actually fixed by $N_L$ (MHV) or $C^{(L)}$ (NMHV), both of which are shuffle products of $E_1$ and lower loop results. This simplifies the bootstrap calculation in two ways. First, the integrability conditions for auxiliary letters can be greatly simplified. On antisymmetric adjacent pairs we use the block operator $M_{312}\oplus\mathbf 1_{5112}$, with $M_{312}$ the integrability matrix on the DCI alphabet. The identity block sets each antisymmetric coefficient involving an auxiliary letter to zero. This holds directly for $E_1$. Adjacent letters drawn from different shuffle factors cancel in pairs, so the same condition holds for $N_4$. This block equation on $E_4$ is then equivalent to ordinary integrability of $R_4$. Second, if $\mathcal P$ selects a forbidden endpoint of the remainder or words containing an auxiliary letter, we can impose $\mathcal P E_4=\mathcal P N_4$ with $N_4$ of Eq.~\eqref{eq:mhvnorm}. This is called \textit{normalization matching}. After normalization matching the difference $E_4-N_4$ has only DCI letters. The auxiliaries cancel in $R_4$. Similar things happen to NMHV amplitudes. Extended Steinmann conditions act on ordered pairs in a symbol word and are imposed alongside integrability for both minimally normalized symbols. There are totally 76 ordered overlapping multiparticle channel pairs and they span 136 independent ES constraints for adjacent slots in the enlarged $328=312+16$ alphabet.

We show the process of sewing and fixing remaining parameters in Table~\ref{tab:bootstrap-flow}.
\begin{table}[tbp]
\centering\footnotesize
\begin{tabular}{@{}l c c@{}}
\toprule
Bootstrap stage / constraint & 4-loop MHV ($5\mid 3$) & 3-loop NMHV ($5\mid 1$) \\
\midrule
Minimal-normalization ansatz & $40\,256\times 8642$ & $40\,256\times 861$ \\
Normalization matching  & $37\,267\,800({=}
7160{\times}5205)$ & $4\,410\,560({=}7160{\times}616)$ \\
Galois-even sector & $36\,174\,750({=}6950{\times}5205)$ & $4\,281\,200({=}6950{\times}616)$ \\
Central sewing \& $D_8$ symmetry & $3$ & $43$ \\
Spurious-pole cancellation ($50$ poles) & --- & $2$ \\
Adjacent collinear limit & $0$ & $0$ \\
\bottomrule
\end{tabular}
\caption{Remaining free parameters in the minimal-normalization bootstraps of $E_4=R_4+N_4$ ($5\mid 3$) and $E_{{\rm NMHV},3}=B_3+C^{(3)}$ ($5\mid 1$) inside the unified $312$-letter alphabet ($328$-letter minimal-normalization frame). Both share the same $40\,256$-dimensional weight-five prefix space, which reduces to $7160$ after normalization matching and to $6950$ after restricting to the Galois-even (invariant under sign flips of the four square roots) sector. The adjacent two-particle collinear restriction has rank $3$ (MHV) and $2$ (NMHV) on the remaining homogeneous solutions. After fixing these parameters, we verify the complete normalization-aware boundaries $\operatorname{Col}E_4=\Sym(\cR_7^{(4)})+\operatorname{Col}N_4$ and $\operatorname{Col}E_{{\rm NMHV},3}=\Sym(\cB_7^{(3)})+\operatorname{Col}C^{(3)}$ (across all $15$ independent seven-point components), including all terms containing the collinear regulator.}
\label{tab:bootstrap-flow}
\end{table}

To obtain a compact sewing-matrix representation~\cite{sewMatrix}, we subtract $N_4$ and $C^{(3)}$ and represent $R_4=E_4-N_4$ and $B_3=E_{{\rm NMHV},3}-C^{(3)}$ in $4\mid1\mid3$ and $4\mid1\mid1$ form, respectively,
\begin{equation}\label{eq:storage}
\begin{aligned}
 R_4&=\sum_{\alpha,\ell,\beta}
 N^{(4)}_{\beta,\,312\alpha+\ell}\,
 F^R_{4,\alpha}\otimes[\ell]\otimes L^R_{3,\beta}, \\
B_3&=\sum_{s=0}^{3}\mathcal{Y}^{(s)}
 \sum_{\alpha,\ell_5,\ell_6}
 M^{(s)}_{\alpha,\,312\ell_5+\ell_6}\,
 F^R_{4,\alpha}\otimes[\ell_5]\otimes[\ell_6]
 \;+\;\text{(dihedral images)}
\end{aligned}
\end{equation}
where $F^R_{4,\alpha}$ ($0\le\alpha<8872$) and $L^R_{3,\beta}$
($0\le\beta<5205$) span the standard (non-ES) $312$-letter remainder
weight-four prefix and weight-three suffix spaces, and $[\ell]$
($0\le\ell<312$) runs over the 312-letter alphabet. The $D_8$ orbits of the four seeds $\mathcal Y^{(s)}$ span summands of dimensions $8,16,8,3$, accounting for all 35 independent five-bracket components.
The indices $\ell_5,\ell_6$ also run from 0 to 311. The $1120$-dimensional BDS $\bar Q$ final-entry space constrains the combined five-bracket and final-letter tensor after summing the dihedral images. Both $N^{(4)}_{\beta,\,312\alpha+\ell}$ and $M^{(s)}_{\alpha,\,312\ell_5+\ell_6}$ are coefficient matrices.

\subsection{The new algebraic MHV sectors}\label{sup:antipode}

Let $\Pi_{j,s}$ retain words with a Galois-odd letter on quadratic cover $s$ in slot $j$. For each alternating-edge cover $s\in\{C,D\}$, the odd letters occur in pairs in slots four and five. The bare root logarithms $[r_C]$ and $[r_D]$ are absent from every slot of $R_4$ (Table~\ref{tab:slot-stats-mhv}). The corresponding contribution factorizes into two weight-four tensors $F_s,\widetilde F_s$,
\begin{equation}
 R_s^{\rm new}\equiv\Pi_{4,s}R_4=\Pi_{5,s}R_4
       =F_s\otimes\widetilde F_s.
\end{equation}
Let $\mathcal T$ transpose the $3\times3$ array $(x_{3(i-1)+j})_{i,j=1}^3$ of web coordinates, which is equivalent to a composition of Grassmannian duality $\mathcal{D}$: $\langle I\rangle\to \langle \{1,\ldots,8\}\setminus I\rangle$ and dihedral reflection $\refl$. $\mathcal T^{\ast}\langle I\rangle=\langle \{1,\ldots,8\}\setminus (9-I)\rangle$. For instance, $\mathcal T^{\ast}\langle 1357\rangle=\langle 1357\rangle$. Both $\mathcal D$ and $\refl$ exchange the two alternating-edge covers. Their composition $\cT$ preserves each homogeneous discriminant, $\Delta_{\rm even}$ and $\Delta_{\rm odd}$, while the normalized roots can acquire rational factors (Sec.~\ref{sup:geometry}). With consistent sheet choices, transposition followed by reversal exchanges $F_s,\widetilde F_s$ up to reciprocal normalization constants. These cancel in the full tensor, giving
\begin{equation}
 \operatorname{rev}_8(\mathcal T^*R_s^{\rm new})=R_s^{\rm new}.
 \label{eq:new-antipode}
\end{equation}
Here $\operatorname{rev}_8$ reverses the eight entries of words. The antipode has positive sign at this weight, so the identity is an antipodal symmetry of the new-root contribution. Independent of the bootstrap, the following arguments from only integrability, the endpoint conditions and the Galois-even condition give strong constraints on the possible form of $R_s^{\rm new}$.

{\emph{Excluding the bare root logarithms.}
Suppose one entry of an adjacent pair has already been restricted to $A_{\rm box}$. At a generic smooth point of the ramification divisor $r_s=0$, the one-form $\dlog r_s$ has residue one, while the odd ratios are regular and nonzero. Taking the residue of the wedge equation with all other entries fixed therefore gives a constant linear combination of the tangential restrictions of $\dlog a$ for $a\in A_{\rm box}$. These restrictions are independent over constants, so the neighboring entry cannot contain $[r_s]$. The same residue argument applies to both helicities.}

{\emph{Pairing the odd letters.}
For MHV, successive integrability conditions starting from $\mathrm{FE}_{12}$ and $\mathrm{LE}_{24}$ exclude the new odd letters from slots $1$--$3$ and $6$--$8$, respectively. At each step the residue test excludes $[r_C]$ and $[r_D]$ from the next slot, covering slots $2,3,4$ from the left and $7,6,5$ from the right. Only slots four and five can contain odd letters on a new cover. The Galois-even condition requires any such letter to be paired with another odd letter on the same cover.}

The weight-eight sector therefore splits into two integrable weight-four halves meeting at slots $(4,5)$. For a given new cover $s\in\{C,D\}$, imposing integrability on pairs of one of the 274 Galois-even letters in $A_{\rm box}$ and one of the nine $s$-odd letters in $\cO_s=\{\ell_{s,j}\mid 1\le j\le 9\}$ leaves a $66$-dimensional integrable pair kernel $K(\mathcal{O}_s)$. On the left half, joining the $114$-dimensional weight-two Galois-even integrable prefix space (slots $1,2$) to $K(\mathcal{O}_s)$ (slots $3,4$) yields $114\times 66=7524$ candidates, which the $(2,3)$ integrability wedge reduces to a unique one-dimensional line generated by $F_s$. Symmetrically on the right
half, joining the $383$-dimensional integrable suffix space (slots
$7,8$) to $K(\mathcal{O}_s)$ (slots $5,6$) yields $383\times 66=25\,278$
candidates, which the $(6,7)$ integrability wedge likewise reduces to a unique one-dimensional line, realized explicitly by $\operatorname{rev}_4(\mathcal{T}^*F_s)$. Consequently, integrability and endpoint conditions alone force the factorization $R_s^{\rm new}=c_s\,F_s\otimes\operatorname{rev}_4(\mathcal{T}^*F_s)$ and its antipodal symmetry~\eqref{eq:new-antipode}, while cyclic
symmetry gives $c_{C}=c_{D}$, leaving only a single overall constant ($c_s=\tfrac12$, fixed by the central $(4,5)$ wedge against
the remaining part of $R_4$).

\emph{An explicit solution.} We give the even-cover ($r_C$) formula,
taking $j$ modulo four and $i=2j$. With $y_j=\cyc^{2j-2}y_1$, $T_C$, $r_C$ of
Sec.~\ref{sup:letters}, 
we define the weight-one symbols
\begin{equation}
 \begin{aligned}
  Y_j&=[y_j], &
  B'_j&=[1-y_j]=[y_j\,a_{11,2j-1}], &
  C'_j&=[1-y_j-y_{j+1}]=[y_j\,a_{19,2j-1}],\\
  J_j&=[\ell_{C,j}], &
  S&=\sum_{j=1}^{4} J_j, &
  Z'_j&=S-J_{j-1},
 \end{aligned}
\end{equation}
where $\ell_{C,j}=\cyc^{2j-2}\chi_C(0)$ ($j=1,\ldots,4$) are
the first four odd letters of Eq.~\eqref{eq:wlists}. Only two
non-Pl\"ucker orbits of Table~\ref{tab:seeds-summary} enter this factor,
namely $a_{11,2j-1}$ ($\bl{Q_8}$) and $a_{19,2j-1}$ ($\bl{C_7}$):
\[
 1-y_1=y_1\,a_{11,1},
 \qquad
 1-y_1-y_2=y_1\,a_{19,1},
\]
with the remaining three pairs given by $\cyc^{2j-2}$. Using
juxtaposition for ordered tensor products and $\shuffle$ for shuffles, a
generator of the left line is
\begin{align}
 F_C=\sum_{j=1}^4\big\{&
 (Y_j\shuffle Y_{j+1}\shuffle Y_{j+2})J_j
 +\big[Y_j\shuffle(Y_{j+1}+Y_{j-1}-Y_{j+2})\big]B'_j Z'_j+\big(Y_jB'_j+Y_{j+1}B'_{j+1}-Y_j\shuffle Y_{j+1}\big)C'_j S \nonumber\\
 &-Y_j B'_j\big[(Y_j+Y_{j+1}+Y_{j-1})J_{j-1}
                  +(Y_{j+2}+2B'_j)Z'_j\big]\big\}.
 \label{eq:Fcompact}
\end{align}
The integrability of $F_C$ can be verified straightforwardly by expressing $r_C\,\dl\ell_{C,j}$ as a rational one-form in $y_1,\ldots,y_4$, and we have checked directly that it agrees with the left factor extracted from the four-loop bootstrapped result. Applying the involution $\mathcal{T}^*$ and reversing the slots likewise reproduces the right factor, yielding
\begin{equation}
 R_s^{\rm new}=c_s\, F_s\otimes\operatorname{rev}_4(\mathcal{T}^*F_s),
 \label{eq:pairformula}
\end{equation}
with $F_D=\cyc F_C$ and $c_C=c_D=\tfrac12$, which establishes Eq.~\eqref{eq:new-antipode}. Note that $R_s^{\rm new}$ is not integrable on its own across the central $(4,5)$ interface. Its Galois-even $(4,5)$ wedge cancels against that of the remaining part of $R_4$.

\subsection{The common prefix for the four-mass-box type algebraic sector}\label{sup:rootsectors}

Throughout this subsection, $s\in\{A,B\}$ labels the two four-mass-box quadratic covers $r_A=\sqrt{\Delta_{1357}}$ and $r_B=\sqrt{\Delta_{2468}}$, associated with the dual-space cusp quadruples $(1,3,5,7)$ and $(2,4,6,8)$, respectively. As before, $\Pi_{j,s}$ retains words with a Galois-odd letter on cover $s$ in slot $j$. In terms of the four-mass cross ratios $u_A,v_A$ defined above (and $u_B=\cyc\,u_A$, $v_B=\cyc\,v_A$), introduce $z_s,\bar z_s$ by $u_s=z_s\bar z_s,\, v_s=(1-z_s)(1-\bar z_s)$.
With a fixed ordering of $z_s,\bar z_s$, the weight-two four-mass box symbol is
\begin{equation}
 B_s=\tfrac12\bigl([v_s]\otimes[z_s/\bar z_s]
        -[u_s]\otimes[(1-z_s)/(1-\bar z_s)]\bigr).
 \label{eq:letter-box}
\end{equation}
At lower loops, the projections
\[
 \Pi_{3,s}R_3=B_s\otimes T_{{\rm MHV},s},\qquad
 \Pi_{3,s}B_2=B_s\otimes T_{{\rm NMHV},s}
\]
uniquely determine the weight-four MHV tail $T_{{\rm MHV},s}$ and the weight-two NMHV tail $T_{{\rm NMHV},s}$ (which carries the five-bracket index), including their relative normalization in a common coupling convention. Equation~\eqref{eq:common4} states that at the next loop order, both $R_4$ and $B_3$ retain these same lower-loop tails while replacing $B_s$ by the same weight-four prefix $P_s^{(4)}$.

To test Eq.~\eqref{eq:common4} without any free rescaling between helicities, fix a nonzero tail coordinate $q$ of $T_{{\rm MHV},s}$ (and similarly a nonzero tail and five-bracket coordinate $q'$ of $T_{{\rm NMHV},s}$) and read off the weight-four prefix in the shared $8\,872$-dimensional basis $F^R_{4,p}$ via
\[
 (P_s^{(4)})_p=\frac{(\Pi_{5,s}R_4)_{pq}}{(T_{{\rm MHV},s})_q}
             =\frac{(\Pi_{5,s}B_3)_{pq'}}{(T_{{\rm NMHV},s})_{q'}} .
\]
Swapping $z_s\leftrightarrow\bar z_s$ flips the sign of $B_s$, hence flips the signs of both tails and of the extracted prefix identically. Substituting the resulting $P_s^{(4)}$ back into Eq.~\eqref{eq:common4} checks every tail column, including those where the tail vanishes. Across both covers $s\in\{A,B\}$, the MHV and NMHV extractions agree identically across all $18\times 8\,872=159\,696$ pairs of a fifth-slot odd letter and a weight-four prefix coordinate, including terms whose second entry is rational.

If we further project onto a second-slot odd letter on the same cover $s$, the integrable weight-two first-entry space with an $s$-odd second entry is one-dimensional and spanned by $B_s$, so
\[
 \Pi_{2,s}P_s^{(4)}=B_s\otimes K_s,
\]
and consequently $\Pi_{2,s}\Pi_{5,s}R_4=B_s\otimes K_s\otimes T_{{\rm MHV},s}$ and $\Pi_{2,s}\Pi_{5,s}B_3=B_s\otimes K_s\otimes T_{{\rm NMHV},s}$ share the same weight-two middle tensor $K_s$. The MHV statement holds equally for the BDS-normalized four-loop amplitude, since the shift $\tfrac12 R_2\shuffle R_2$ contains no odd letters.

\emph{Why different roots do not mix.} Both $R_4$ and $B_3$ are even under exchange of every square-root sign. Any word containing odd letters from two distinct covers $s\ne t$ must therefore carry at least two odd letters from each cover, filling all four available slots $2$--$5$. For every pair of distinct covers, the $9\times 9=81$ wedges between their odd letters are linearly independent, so integrability in the corresponding mixed-odd character forces the coefficients of adjacent $s$-odd and $t$-odd letters to be symmetric under exchanging the two slots. Repeatedly swapping adjacent odd letters from different covers would therefore produce a nonzero word with distinct covers in slots $2$ and $3$. Only the four-mass covers $s,t\in\{A,B\}$ can enter slots $2$ and $3$, where for fixed remaining entries the two orders must have three-entry prefixes $B_s\otimes \omega_t$ and $B_t\otimes \omega_s$ (with $\omega_s,\omega_t$ odd on covers $s,t$). Exchanging slots $2$ and $3$ in the latter tensor places the single vector $\omega_s$ in slot $2$ (a one-dimensional slot-$2$ span), whereas $B_s\otimes \omega_t$ has rank two by Eq.~\eqref{eq:letter-box}, a contradiction unless both vanish.

\section{Schubert construction and Wilson-loop graph}\label{sup:geometry}

\begingroup
\newcommand{\sTwoRev}[1]{#1}
\edef\sTwoPrevFig{\arabic{figure}}
\setcounter{figure}{0}
\renewcommand{\thefigure}{S\arabic{figure}}
\renewcommand{\theHfigure}{supp.\arabic{figure}}

The four-line Schubert problem associated with the cut in
Fig.~\ref{fig:covers}(c) gives the quadratic covers $r_C$ and $r_D$
for the even and odd edges, respectively. On each cover, comparison
of the two solutions with rational marks gives the nine independent
odd letters of Eq.~\eqref{eq:wlists}. Seven of these occur in the
four-loop MHV remainder symbol $R_4$. The four endpoint logarithms
obtained by differentiating and cutting the ordered graph in
Fig.~\ref{fig:covers}(b) span the fourth entry of the corresponding
projection. Their images under the web transposition $\cT$ span the
fifth entry and add three independent directions.

\subsection{\texorpdfstring{Nine independent odd letters from the two Schubert solutions}{Nine independent odd letters from the two Schubert solutions}}

For $i\in\mathcal I_{\rm e}=\{2,4,6,8\}$, a point $q_i$ on the
null line through $x_i,x_{i+1}$ corresponds to a line
$\ell_i=(Z_i,Z_{i-1}+\tau_i Z_{i+1})$ in the pencil through $Z_i$ in
$(i{-}1\,i\,i{+}1)$, with $Z_{i+8}=-Z_i$. The two cusps correspond to
$\tau_i=0,\infty$, respectively. Null separation of $q_i,q_{i+2}$ imposes
$\ell_i\cap\ell_{i+2}\ne\varnothing$, giving the M\"obius transformation
\begin{equation}
\begin{aligned}
 \tau_{i+2}&=\frac{a_i}{b_i-a_{i+1}\tau_i},
 &\qquad T_i&=\begin{pmatrix}0&a_i\\-a_{i+1}&b_i\end{pmatrix},\\
 a_i&=\langle i{-}1,i,i{+}1,i{+}2\rangle,
 &b_i&=\langle i{-}1,i,i{+}2,i{+}3\rangle.
\end{aligned}
 \label{eq:edge-map}
\end{equation}
Throughout Sec.~\ref{sup:geometry}, $a_i$ and $b_i$ denote
the four-brackets in Eq.~\eqref{eq:edge-map} for all $i$ modulo eight.
We use $T_i$ and $M=T_8T_6T_4T_2$ also for their fractional
linear actions. Each fixed point
$\tau_2^\pm=(m_{11}-m_{22}\pm\sqrt{\Delta_{\rm even}})/(2m_{21})$
of Eq.~\eqref{eq:new-discriminant} fixes one sheet on all four edges.
For $b_{\rm even}=\prod_{i\in\mathcal I_{\rm e}}b_i$, the Pl\"ucker relations give
\[
 \sTwoRev{\tr M=b_{\rm even}T_C,\qquad
 \det M=\prod_{i=1}^8 a_i=b_{\rm even}^2\prod_{j=1}^4 y_j,
 \qquad r_C=\frac{\sqrt{\Delta_{\rm even}}}{b_{\rm even}},}
\]
with $y_j,T_C,r_C$ defined in Eq.~\eqref{eq:rcrd}, identifying the homogeneous discriminant with that of
Eq.~(3.28) of Ref.~\cite{tropical}. A one-site shift $\cyc$ gives $r_D$.

Denote the four lines of Eq.~\eqref{eq:main-schubert} by
$L_1,\ldots,L_4$ in the order given. With $P_{ij}=\ell_i\cap\ell_j$,
the line $\Lambda=(P_{24}P_{68})$ meets $L_1,L_3$ at $P_{24},P_{68}$
respectively. It also meets $L_2=(46)$ and $L_4=(82)$ since it lies
in the planes spanned by $\ell_4,\ell_6$ and $\ell_8,\ell_2$. Conversely, joining
$\Lambda\cap L_1$ to $Z_2,Z_4$ and $\Lambda\cap L_3$ to $Z_6,Z_8$
reconstructs the four $\ell_i$, with the other two incidences imposing
the remaining null separations.

On the pencil through $Z_i$, sheet exchange inverts the cross
ratio $\operatorname{cr}_i(m,n)=(\tau_i^+-m)(\tau_i^--n)/
[(\tau_i^--m)(\tau_i^+-n)]$ for rational marks $m,n$~\cite{schubert}.
The endpoints $0,\infty$ and the mark
$\tau_{i|jk}=-\br{i,j,k,i{-}1}/\br{i,j,k,i{+}1}$ selected by the
plane $(ijk)$ give
\begin{equation}
 U_{i|jk}=\sTwoRev{\operatorname{cr}_i(\tau_{i|jk},\infty)=}
 \frac{\tau_i^+-\tau_{i|jk}}{\tau_i^--\tau_{i|jk}},
 \qquad X_i=\sTwoRev{\operatorname{cr}_i(\infty,0)=}\frac{\tau_i^-}{\tau_i^+}.
 \label{eq:marked-odd-ratios}
\end{equation}
Taking $m_i=\tau_{i|i+2,i+4}$ gives four $A_i=U_{i|i+2,i+4}$
in addition to the four $X_i$ [Fig.~\ref{fig:s2-pencil}(a)].
The intersections of $\Lambda^\pm$ with $L_1,\ldots,L_4$ have coordinates
$(0,z_\pm,\infty,1)$ [Fig.~\ref{fig:s2-pencil}(b)]. Of the two odd ratios
formed from $z_\pm$ and $1-z_\pm$, only the latter adds a direction,
\begin{equation}
 \sTwoRev{\frac{z_+}{z_-}=\prod_{i\in\mathcal I_{\rm e}}X_i,\qquad
 Y=\frac{1-z_+}{1-z_-},\qquad}
 \mathcal G=(X_2,X_4,X_6,X_8,Y,\sTwoRev{A_2,A_4,A_6,A_8}).
 \label{eq:geometric-odd-basis}
\end{equation}

\begin{figure}[htbp]
\centering
\begin{tikzpicture}[x=1cm,y=1cm,font=\small,line cap=round,line join=round,
 ink/.style={text=black!78!blue},
 fixed/.style={draw=black!46,line width=.75pt},
 pluscut/.style={draw=teal!85!black,line width=1.1pt},
 minuscut/.style={draw=orange!60!black,dashed,line width=1.1pt}]
 \coordinate (origin) at (3.2,.2);
 \fill[black!3] (0,2.55)--(6.4,2.55)--(origin)--cycle;
 \draw[fixed] (-.2,2.55)--(6.6,2.55);
 \draw[fixed] (0,2.55)--(origin)--(6.4,2.55);
 \draw[pluscut] (origin)--(1.35,2.55);
 \draw[minuscut] (origin)--(5.05,2.55);
 \draw[black!75] (origin)--(2.62,2.55);
 \draw[black!75,densely dotted,line width=.9pt] (origin)--(3.78,2.55);
 \foreach \pos/\markname in {0/0,2.62/m_2,3.78/\tilde\tau,6.4/\infty}{
  \filldraw[fill=white,draw=black!75,line width=.8pt] (\pos,2.55) circle(2pt)
    node[above=2pt,ink] {$\markname$};
 }
 \fill[teal!85!black] (1.35,2.55) circle(2.35pt) node[above=2pt] {$\tau_2^+$};
 \fill[orange!60!black] (5.05,2.55) circle(2.35pt) node[above=2pt] {$\tau_2^-$};
 \fill[black!75] (origin) circle(1.9pt) node[below=1pt] {$Z_2$};
 \node[below left=1pt,ink] at (0,2.55) {$Z_1$};
 \node[below right=1pt,ink] at (6.4,2.55) {$Z_3$};
 \node[ink] at (3.2,-.61) {\textbf{(a)}\enspace Marks on the pencil at $Z_2$};
 \begin{scope}[xshift=8.45cm]
  \foreach \xx/\yy/\lab in {.34/0/1,1.68/2.13/2,4.0/3.57/3,5.3/5.77/4}{
   \draw[fixed] (\xx,2.55)--(\yy,.22) node[midway,fill=white,inner sep=1.6pt,ink] {$L_{\lab}$};
  }
  \draw[pluscut] (-.38,2.55)--(6.1,2.55) node[right,text=teal!85!black] {$\Lambda^+$};
  \draw[minuscut] (-.38,.22)--(6.1,.22) node[right,text=orange!60!black] {$\Lambda^-$};
  \foreach \xx/\lab in {.34/0,1.68/z_+,4.0/\infty,5.3/1}
   \fill[teal!85!black] (\xx,2.55) circle(2.25pt) node[above=2pt] {$\lab$};
  \foreach \xx/\lab in {0/0,2.13/z_-,3.57/\infty,5.77/1}
   \fill[orange!60!black] (\xx,.22) circle(2.25pt) node[below=2pt] {$\lab$};
  \node[ink] at (2.92,-.61) {\textbf{(b)}\enspace Marks on the two transversals};
 \end{scope}
\end{tikzpicture}
\caption[The two Schubert solutions and their rational marks]{(a) The pencil through $Z_2$ parametrized by its intersection with $(13)$.
The marks $m_2,\tilde\tau$ correspond to $\mu,\tilde\mu$ in Eq.~\eqref{eq:chiC}.
(b) The four intersections on each transversal $\Lambda^\pm$, with no real ordering implied.}
\label{fig:s2-pencil}
\end{figure}
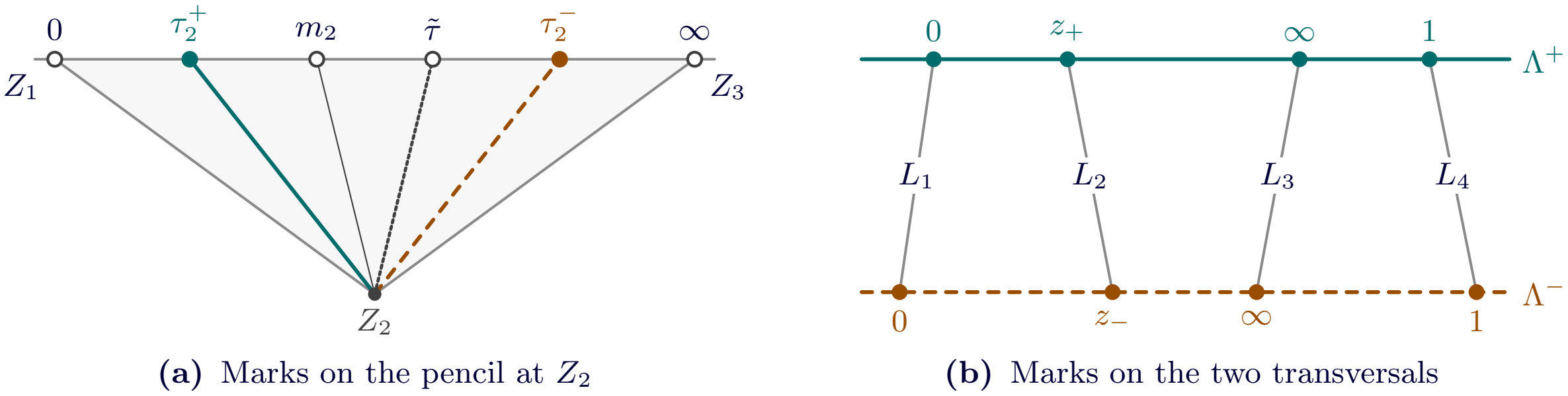

To derive the first relation in Eq.~\eqref{eq:geometric-odd-basis},
write $P=P_{24}$ and $Q=P_{68}$ on either sheet. Since
$P_{i,i+2}=\ell_i\cap(i{+}1\,i{+}2\,i{+}3)$, we may choose the representatives
\begin{equation}
 P_{i,i+2}=Z_{i-1}+\tau_i Z_{i+1}
 -\frac{\br{i{-}1,i{+}1,i{+}2,i{+}3}}{a_{i+1}}Z_i,
 \qquad i=2,6.
 \label{eq:s2-representatives}
\end{equation}
Since $P_{i,i+2}$ also lies on $\ell_{i+2}$, the coefficient of
$Z_{i+1}+\tau_{i+2}Z_{i+3}$ in the basis of that line is
$-a_i/(a_{i+1}\tau_{i+2})$, as follows by contracting with
$(i\,i{+}1\,i{+}2)$. With $P,Q$ at $0,\infty$, the planes $(465)$
and $(821)$ cut out the marks on $(46)$ and $(82)$, respectively. Thus
\begin{equation}
 z=\frac{\br{P465}\br{Q821}}{\br{Q465}\br{P821}},\qquad
 \frac{\br{P465}}{\br{Q465}}=\frac{a_2a_4}{a_3a_5\tau_4\tau_6},\qquad
 \frac{\br{P821}}{\br{Q821}}=-\frac{a_1a_7\tau_2\tau_8}{a_6a_8}.
 \label{eq:s2-transversal}
\end{equation}
Thus $z_\pm=-\prod_{i\in\mathcal I_{\rm e}}\frac{a_i}{a_{i+1}\tau_i^\pm}$.
The common prefactor cancels in $z_+/z_-=\prod_{i\in\mathcal I_{\rm e}}X_i$.

The same intersections relate $Y$ to the ninth letter of
Eq.~\eqref{eq:wlists}. The point at $1$ is $P-\br{P821}Q/\br{Q821}\in(82)$,
so $\br{P682}=\br{P821}\br{Q682}/\br{Q821}$. The point at $z$ is
$P-z\,\br{P821}Q/\br{Q821}\in(46)$. Contracting it with $(682)$ and
$(567)$ picks out its $Z_4$ component in both cases. Since $Q\in(567)$,
we obtain
\begin{equation}
 (1-z)\frac{\br{P821}}{\br{Q821}}\br{Q682}
 =(1-z)\br{P682}
 =\frac{\br{4682}}{\br{4567}}\br{P567}.
 \label{eq:s2-complement}
\end{equation}
Substituting Eq.~\eqref{eq:s2-representatives} and using the Pl\"ucker
relation for $\tilde\mu$ in Eq.~\eqref{eq:chiC} gives
\[
 \br{Q682}=\br{7682}(\tau_6-m_6),\qquad
 \br{P567}=\br{3567}(\tau_2-\tilde\tau),\qquad
 \tilde\tau=\frac{\br{1345}\br{2567}-\br{2345}\br{1567}}{a_3\br{3567}}
 =\frac{b_2}{a_3}\tilde\mu.
\]
Here $\tilde\tau$ is the mark for which $\ell_2$ meets $(345)\cap(567)$
[Fig.~\ref{fig:s2-pencil}(a)]. Dividing Eq.~\eqref{eq:s2-complement} on the
$+$ sheet by its counterpart on the $-$ sheet gives a factor $A_6$ from
$\br{Q682}$ and $1/(X_2X_8)$ from $\tau_2\tau_8$ in
Eq.~\eqref{eq:s2-transversal}. With $v_1=a_3\tau_2/b_2$ as in
Sec.~\ref{sup:dictionary}, we obtain
\begin{equation}
 \frac{Y A_6}{X_2X_8}
 =\frac{\br{P^+567}}{\br{P^-567}}
 =\frac{v_1^+-\tilde\mu}{v_1^--\tilde\mu}
 =\frac{1}{\chi_C(\tilde\mu)},\qquad
 \ell_{C,9}=\chi_C(\tilde\mu)=\frac{X_2X_8}{Y A_6}.
 \label{eq:s2-ninth}
\end{equation}

The independence of the nine letters can be easily checked numerically.

The central entries of Eq.~\eqref{eq:pairformula} differ by a change
of marks. Indeed, $T_8$ maps $(m_8,\infty)$ to $(\tau_{2|84},0)$, so
$A_8=\operatorname{cr}_2(\tau_{2|84},0)$ and Eq.~\eqref{eq:TX} gives
$\cT^*X_2=X_2 A_2/A_8=\operatorname{cr}_2(m_2,\tau_{2|84})$.
On the lift fixing $\sqrt{\Delta_{\rm even}}$,
$\cT^*r_C=(b_{\rm even}/\cT^*b_{\rm even})r_C$.
The prefixes $Y_jY_{j+1}Y_{j+2}$ in Eq.~\eqref{eq:Fcompact} isolate
$J_j=[\ell_{C,j}]$, giving the identity minor used below.
\setcounter{figure}{\sTwoPrevFig}
\endgroup

\subsection{From the nine candidate letters to the seven directions in the amplitude}\label{sup:dictionary}

To connect the algebraic basis~\eqref{eq:wlists} of Sec.~\ref{sup:letters} to the geometric Schubert basis $\mathcal G$ of Eq.~\eqref{eq:geometric-odd-basis}, rescale the even-edge coordinates of Eq.~\eqref{eq:edge-map} to $v_j=a_{2j+1}\tau_{2j}/b_{2j}$ ($j\bmod 4$). They obey $v_{j+1}=y_j/(1-v_j)$ with $y_j=a_{2j}a_{2j+3}/(b_{2j}b_{2j+2})$ of Sec.~\ref{sup:letters}, and the plane mark $\tau_{2|46}$ maps to $\mu=a_3\tau_{2|46}/b_2$ in Eq.~\eqref{eq:chiC}. The fixed-point equation of the rescaled return matrix at $j=1$ has roots $v_1^\pm=(S_2\mp r_C)/[2(1-y_2-y_3)]$, which immediately gives
\[
 \chi_C(0)=\frac{v_1^-}{v_1^+}=\frac{\tau_2^-}{\tau_2^+}=X_2,\qquad
 \chi_C(\mu)=\frac{v_1^--\mu}{v_1^+-\mu}=\frac{\tau_2^--\tau_{2|46}}{\tau_2^+-\tau_{2|46}}=\frac{1}{A_2}.
\]
On coherent sheets, the nine-letter basis~\eqref{eq:wlists} on the even cover $r_C$ therefore takes the monomial form
\begin{equation}
 \ell_{C,k}=X_{2k}\quad(k=1,2,3,4),\qquad
 \ell_{C,k}=\frac{A_{2(k-3)}}{A_2}\quad(k=5,6,7),\qquad
 \ell_{C,8}=\frac{1}{A_2},\qquad
 \ell_{C,9}=\frac{X_2 X_8}{Y A_6}.
 \label{eq:monomials}
\end{equation}
The odd-cover basis $\ell_{D,k}=\cyc\,\ell_{C,k}$ ($1\le k\le 9$) follows by a one-site cyclic shift. The $9\times 9$ exponent matrix expressing $(\ell_{C,1},\ldots,\ell_{C,9})$ in the geometric basis $\mathcal G=(X_2,X_4,X_6,X_8,Y,A_2,A_4,A_6,A_8)$ has determinant $-1$, so Eq.~\eqref{eq:monomials} is an exact integral change of multiplicative basis.

The action of the involution $\cT^*\langle I\rangle=\langle\{1,\ldots,8\}\setminus(9-I)\rangle$ of Sec.~\ref{sup:antipode} on the endpoint ratios is especially simple. On the lift preserving the sign of the homogeneous square root $\sqrt{\Delta_{\rm even}}$,
\begin{equation}
 \cT^*X_i=X_h\,\frac{A_h}{A_{h-2}},\qquad h=4-i\pmod 8\quad(i\in\{2,4,6,8\}),
 \label{eq:TX}
\end{equation}
which in the basis~\eqref{eq:wlists} reads explicitly
\[
 \cT^*\ell_{C,1}=\frac{\ell_{C,1}}{\ell_{C,7}},\qquad
 \cT^*\ell_{C,2}=\frac{\ell_{C,4}\ell_{C,7}}{\ell_{C,6}},\qquad
 \cT^*\ell_{C,3}=\frac{\ell_{C,3}\ell_{C,6}}{\ell_{C,5}},\qquad
 \cT^*\ell_{C,4}=\ell_{C,2}\ell_{C,5}.
\]
These relations are verified directly in the positive-web parameterization of Sec.~\ref{sup:letters}. Choosing the opposite sheet lift inverts every image in Eq.~\eqref{eq:TX}.

For a symbol tensor, the space occupied by a given slot is the span of vectors obtained by contracting all other slots. Using the $4\times 4$ identity minor of $F_C$ in Eq.~\eqref{eq:Fcompact} together with the factorized form~\eqref{eq:pairformula} and Eq.~\eqref{eq:TX}, the slot-four and slot-five odd-letter spaces on the $r_C$ cover are
\begin{align}
 \mathcal U_4&=\spn\bigl\{[\ell_{C,1}],\,[\ell_{C,2}],\,[\ell_{C,3}],\,[\ell_{C,4}]\bigr\}, \nonumber\\
 \mathcal U_5&=\spn\bigl\{[\ell_{C,1}/\ell_{C,7}],\,[\ell_{C,2}\ell_{C,5}],\,[\ell_{C,3}\ell_{C,6}/\ell_{C,5}],\,[\ell_{C,4}\ell_{C,7}/\ell_{C,6}]\bigr\}, \nonumber\\
 \mathcal U_4\cap\mathcal U_5&=\QQ\,[\ell_{C,1}\ell_{C,2}\ell_{C,3}\ell_{C,4}].
 \label{eq:seven}
\end{align}
Indeed, the three ratio letters $[\ell_{C,5}],[\ell_{C,6}],[\ell_{C,7}]$ cancel from a linear combination of the four generators of $\mathcal U_5$ if and only if all four coefficients are equal, leaving the single common direction $[\ell_{C,1}\ell_{C,2}\ell_{C,3}\ell_{C,4}]=[X_2X_4X_6X_8]$. Hence $\mathcal U_4+\mathcal U_5=\spn\{[\ell_{C,1}],\ldots,[\ell_{C,7}]\}$ has dimension $4+4-1=7$. Because $\mathcal U_5$ involves the plane marks $A_i$ only through the consecutive ratios $A_h/A_{h-2}$, neither the overall mark $\ell_{C,8}=A_2^{-1}$ nor the transversal letter $\ell_{C,9}=X_2X_8/(YA_6)$ enters either slot. A one-site shift gives the identical $7$-dimensional span $\spn\{[\ell_{D,1}],\ldots,[\ell_{D,7}]\}$ on the $r_D$ cover, directly explaining why Table~\ref{tab:slot-stats-mhv} displays $4+4=8$ odd $C,D$ letters in slot four, $7+7=14$ in slot five and in the union, and no appearances of $\ell_{C/D,8}$ or $\ell_{C/D,9}$ in $R_4$.

\subsection{The four endpoint letters from the ordered Wilson-loop graph}\label{sup:wl-endpoint}

\begingroup
\newcommand{\sTwoRev}[1]{#1}
In the ordered graph of Fig.~\ref{fig:covers}(b), the lower
limits $t_j=s_j$ couple successive propagators. For $i=2j$ and
$\kappa_{il}=2p_i\cdot p_l$, the squared separation of $x_i+t p_i$
and $x_{i+2}+s p_{i+2}$ divided by $\kappa_{i,i+1}$ gives
$f_j(t,s)$ in Eq.~\eqref{eq:ordered-wilson-graph} with
\begin{equation}
 \beta_j=-\frac{\kappa_{i,i+2}}{\kappa_{i,i+1}},\qquad
 \gamma_j=\frac{\kappa_{i,i+2}+\kappa_{i+1,i+2}}{\kappa_{i,i+1}},
 \qquad
 1+\gamma_j=\frac{b_i I_{i+2}}{a_i I_{i+3}},\qquad
 \gamma_j+\beta_j=\frac{a_{i+1} I_i I_{i+2}}{a_i I_{i+1} I_{i+3}}.
\end{equation}
At fixed $s_1,\ldots,s_4$ the four $t_j$ integrations factorize.
For $\gamma_j>0$ and $\gamma_j+\beta_j>0$ there are no interior poles.
Continuing the logarithms and the integral along the same path from
this region, we have
\begin{equation}
 J_j^{\rm WL}=\int_{s_j}^1\frac{\mathrm dt}{f_j(t,s_{j+1})}
 =\frac{1}{1-\beta_j s_{j+1}}
 \log\frac{f_j(s_j,s_{j+1})}{(\gamma_j+\beta_j)s_{j+1}},\qquad
 (\gamma_j+\beta_j)\partial_{\gamma_j}J_j^{\rm WL}
 =-\frac{1-s_j}{f_j(s_j,s_{j+1})}.
\end{equation}
The apparent pole at $\beta_js_{j+1}=1$ is removable.
\sTwoRev{Acting on $I_{\rm WL}$ with $\prod_j[(\gamma_j+\beta_j)\partial_{\gamma_j}]$
at fixed $\beta_j$ leaves a fourfold integral with integrand
$\prod_j\big[(1-s_j)/f_j(s_j,s_{j+1})\big]$ and prefactor $\prod_j\beta_j/16$.
The two insertions on edge $i$ now coincide at $q_i=x_i+s_jp_i$
[Fig.~\ref{fig:covers}(c)].}
With $I_i$ as in Eq.~\eqref{eq:E1-symbol}, the pencil coordinate is
$\tau_i=-(I_i/I_{i+1})s_j/(1-s_j)$. Thus the variables of Sec.~\ref{sup:dictionary}
satisfy $v_j=-\frac{\gamma_j+\beta_j}{1+\gamma_j}\frac{s_j}{1-s_j}$
and $y_j=\frac{\gamma_{j+1}+\beta_{j+1}}{(1+\gamma_j)(1+\gamma_{j+1})}$.
The propagator denominators become
\begin{equation}
 \sTwoRev{f_j(s_j,s_{j+1})=\frac{(1-s_j)(1-s_{j+1})}{a_i}\,f_i^{\rm red},\qquad}
 f_i^{\rm red}=a_i-(b_i-a_{i+1}\tau_i)\tau_{i+2}.
 \label{eq:s2-affine}
\end{equation}
On the cut, Eq.~\eqref{eq:edge-map} gives
$T_i w_i^\pm=(b_i-a_{i+1}\tau_i^\pm)w_{i+2}^\pm$ for
$w_i^\pm=(\tau_i^\pm,1)^T$.
In the order $(2,4,6,8)$ only the diagonal and the cyclic shift
contribute to the determinant. The eigenvalues of $M$ and the cut Jacobian are thus
\[
 \begin{aligned}
 \lambda_\pm&=\prod_{i\in\mathcal I_{\rm e}}(b_i-a_{i+1}\tau_i^\pm)
 =m_{21}\tau_2^\pm+m_{22}
 =\tfrac12\bigl(\tr M\pm\sqrt{\Delta_{\rm even}}\bigr),\\
 \textcolor{black}{\mathcal J_\pm}
 &\textcolor{black}{\equiv
 \left.\det\!\left(\frac{\partial f_i^{\rm red}}{\partial\tau_k}\right)
 \right|_{\tau^\pm}
 =\prod_{i\in\mathcal I_{\rm e}}(a_{i+1}\tau_{i+2}^\pm)-\lambda_\pm
 =\frac{\det M}{\lambda_\pm}-\lambda_\pm
 =\lambda_\mp-\lambda_\pm
 =\mp\sqrt{\Delta_{\rm even}}.}
 \end{aligned}
\]

For $s_1=x$, iterate $(N_{j+1},D'_{j+1})=(N_j-D'_j,\beta_jN_j+\gamma_jD'_j)$
from $(N_1,D'_1)=(x,1)$ for $j=1,\ldots,4$. On $f_1=f_2=f_3=0$,
$s_j=N_j/D'_j$ for $j=2,3,4$ and $f_4=(xD'_5-N_5)/D'_4$.
The triangular Jacobian in $(s_2,s_3,s_4)$ has determinant
$\prod_{j=1}^3(D'_{j+1}/D'_j)=D'_4$. Its inverse cancels $D'_4$ in
$1/f_4$. Omitting $\prod_j\beta_j/16$, the oriented residue is
\begin{equation}
 \frac{n(x)\,\mathrm dx}{Q(x)},\qquad
 n(x)=\prod_{j=1}^4(1-N_j/D_j'),\qquad Q(x)=xD'_5-N_5 .
 \label{eq:s2-residue}
\end{equation}
Since $N_j,D'_j$ are at most linear in $x$, $n(x)$ has only rational
poles and $Q$ is generically quadratic. At the cut solutions $s^\pm$
corresponding to $\tau^\pm$, the roots are $r_\pm=s_1^\pm$. In column order
$(s_2,s_3,s_4,s_1)$ the determinant is $D'_4\,\dd(Q/D'_4)/\dd x$ at
$x=r_\pm$. Restoring the original order changes its sign. On the cut,
the factors $(1-s_j)^2$ from Eq.~\eqref{eq:s2-affine} cancel the denominators
in $\partial\tau_i/\partial s_j$, giving
\[Q'(r_\pm)
 =-\left.\det\!\left(\frac{\partial f_j}{\partial s_k}\right)\right|_{s^\pm}
 =-\left(\prod_{i\in\mathcal I_{\rm e}}\frac{I_i}{a_i I_{i+1}}\right)\mathcal J_\pm
 =\pm r_C\prod_{j=1}^4(1+\gamma_j).\]
Thus $\operatorname{disc}_x Q=r_C^2\prod_j(1+\gamma_j)^2$.
Half the difference of the residues $n(r_\pm)/Q'(r_\pm)$ multiplies
$\log[(x-r_+)/(x-r_-)]$ in the primitive. Its endpoint contribution is
\[
 \frac{n(r_+)+n(r_-)}{2Q'(r_+)}
 \log\frac{r_-(1-r_+)}{r_+(1-r_-)}
 =\textcolor{black}{\frac{n(r_+)+n(r_-)}{2r_C\prod_j(1+\gamma_j)}}\log X_2.
\]
Here $(r_+,r_-,1,0)$ maps to $(\tau_2^+,\tau_2^-,\infty,0)$, as in
Eq.~\eqref{eq:main-endpoint}, with the branch fixed by the endpoint difference.
Sheet exchange inverts $X_2$ and reverses the sign of its
coefficient. Cyclic shifts by two sites give $X_4,X_6,X_8$.

For an explicit nonzero coefficient of $\log X_2$, consider the
split-signature momenta
$p_i=\lambda_i\widetilde\lambda_i^T$ with $\lambda_i=(1,i)^T$ and
\begin{equation}
 (\widetilde\lambda_1\ \cdots\ \widetilde\lambda_8)=
 \begin{pmatrix}
 -3/35&1/10&57/35&-5/7&-17/7&1/2&1&0\\
 132/7&-8&-184/7&36/7&58/7&1&0&1
 \end{pmatrix}.
\end{equation}
These give $\beta_j=1$ and $(\gamma_1,\ldots,\gamma_4)=(-2,-2,-2,1)$.
With $\widetilde\lambda_5,\widetilde\lambda_6$ fixed and
$\widetilde\lambda_7,\widetilde\lambda_8$ eliminated by momentum conservation,
the Jacobian of $(\beta_j,\gamma_j)_{j=1}^4$ with respect to
$\widetilde\lambda_1,\ldots,\widetilde\lambda_4$ has absolute determinant
$14375/234$. The $\gamma_j$ are thus locally independent at fixed
$\beta_j$.
For $0<x<1$ the cut positions
$(s_2,s_3,s_4)=((1-x)/(2-x),1/(3-x),(2-x)/(5-2x))$ lie inside
the edges. We find $n(x)=(1-x)/(5-2x)$ and $Q(x)=3(x^2-2x-1)$,
with both roots outside $[0,1]$. Since $D'_4=2x-5<0$, using $1/|D'_4|$
on the real cut reverses the sign in Eq.~\eqref{eq:s2-residue}.
Omitting the overall $1/16$ gives
\begin{equation}
 \int_0^1\frac{(1-x)\,\mathrm dx}{(5-2x)(3+6x-3x^2)}
 =\log(5/3)+\tfrac12\log2+\frac{\sqrt2}{3}\log(3-2\sqrt2).
\end{equation}
Here $(y_1,y_2,y_3,y_4)=(-1,-1,-1,\tfrac12)$, $S_2=6$ and
$r_C^2=18$. With $v_1=-x/(1-x)$ the ordering $r_\pm=1\pm\sqrt2$
selects $r_C=-3\sqrt2$, so $X_2=(6+r_C)/(6-r_C)=3-2\sqrt2$.
The last term thus exhibits $\log\ell_{C,1}$ on the cut of the
differentiated graph.
In $R_4$, the $J_1=[\ell_{C,1}]$ term in Eq.~\eqref{eq:Fcompact}
and $c_C=\tfrac12$ in Eq.~\eqref{eq:pairformula} establish its presence in slot four.
\endgroup
\section{Limits and independent checks}\label{sup:checks}

\subsection{Multi-Regge kinematics}

In $2\to 6$ multi-Regge kinematics (MRK), two incoming gluons collide along a longitudinal beam axis to produce six outgoing gluons with strongly ordered rapidities, while their two-dimensional momenta perpendicular to the beam axis---the \emph{transverse} momenta $\mathbf p_{k,\perp}=(p_k^1,p_k^2)\in\mathbb R^2\cong\mathbb C$---are held fixed. Directly in terms of our dual-space separations $x_{ij}^2=(x_i-x_j)^2$, define the cross ratios and the three small rapidity-gap variables
\begin{equation}
 U_{ij}=\frac{x_{i+1,j}^2\,x_{i,j+1}^2}{x_{i,j}^2\,x_{i+1,j+1}^2},\qquad
 \tau_i^{\rm MRK}=\sqrt{U_{8,i+2}\,U_{1,i+3}}\longrightarrow 0,\qquad i=1,2,3.
\end{equation}
Note that we use $p^{\mu}_k=x^{\mu}_{k+1}-x^{\mu}_k$ whereas Ref.~\cite{dlz} defines $p^{\mu}_{k,\mathrm{ref}}=x^{\mu}_k-x^{\mu}_{k-1}$. The momentum labels differ by a one-site cyclic shift ($p^{\mu}_{k,\mathrm{ref}}=p^{\mu}_{k-1}$). To compare with results there, throughout this subsection we use the momentum numbering of Ref.~\cite{dlz} (with $p_1^{\rm ref},p_2^{\rm ref}$ incoming and $p_3^{\rm ref},\ldots,p_8^{\rm ref}$ produced), and label a physical Mandelstam region by $\sigma=[i,j]$ when the contiguous block of produced particles $p_i^{\rm ref},\ldots,p_j^{\rm ref}$ is analytically continued to negative energy.

In the two-dimensional transverse plane, writing the complexified transverse momenta as $p_k^{\rm ref,\perp}=x_{k,\perp}-x_{k-1,\perp}$ with $p_1^{\rm ref,\perp}=p_2^{\rm ref,\perp}=0$ (so $x_{8,\perp}=x_{1,\perp}=x_{2,\perp}$) leaves six distinct dual transverse points $x_{2,\perp},\ldots,x_{7,\perp}\in\mathbb C$. Dual conformal symmetry acts on this plane by M\"obius transformations, allowing us to fix three points to $(0,1,\infty)$ and map the six points to $(1,0,\rho_1,\rho_2,\rho_3,\infty)$. This defines the three complex transverse coordinates $\rho_1,\rho_2,\rho_3$ and their complex conjugates $\bar\rho_1,\bar\rho_2,\bar\rho_3$ (treated as independent variables in the symbol). In the nine positive-web coordinates $(x_1,\ldots,x_9)$ of Sec.~\ref{sup:letters} (distinct from the dual points $x_k$), MRK corresponds to $x_2,x_5,x_8\to 0$ with $x_1,x_3,x_4,x_6,x_7,x_9$ fixed, and
\begin{align}
 \rho_1&=-\frac{x_1x_4x_7}{1+x_1+x_1x_4}, &
 \rho_2&=-\frac{x_4x_7}{1+x_4}, &
 \rho_3&=-x_7,\nonumber\\
 \bar\rho_1&=-\frac{1}{x_3(1+x_6+x_6x_9)}, &
 \bar\rho_2&=-\frac{1+x_3}{x_3x_6(1+x_9)}, &
 \bar\rho_3&=-\frac{1+x_3+x_3x_6}{x_3x_6x_9}.
\end{align}

Writing $t=2\pi i$, $\lambda_i=\log\tau_i^{\rm MRK}$, and $\lambda^{\boldsymbol k}=\prod_{i=1}^3\lambda_i^{k_i}$ (without factorials), the leading-power expansion of the $L$-loop MHV remainder in region $\sigma$ through next-to-leading logarithmic (NLL) accuracy is
\begin{equation}
 \cR_{8,\sigma}^{(L)}\big|_{\rm LL+NLL}
 =t\sum_{|\boldsymbol k|=L-1}\lambda^{\boldsymbol k}G_{\sigma,\boldsymbol k}^{(L)}
 +\sum_{|\boldsymbol k|=L-2}\lambda^{\boldsymbol k}
 \left(tI_{\sigma,\boldsymbol k}^{(L)}+t^2Q_{\sigma,\boldsymbol k}^{(L)}\right),
 \label{eq:mrk-expansion}
\end{equation}
where $G_{\sigma,\boldsymbol k}^{(L)}$ (leading logarithm, LL) and $Q_{\sigma,\boldsymbol k}^{(L)}$ (two-discontinuity NLL) are transverse functions of maximal symbol weight $L$, while $I_{\sigma,\boldsymbol k}^{(L)}$ (one-discontinuity NLL) has weight $L+1$.

\emph{Extraction from our symbols.} In the limit $x_2,x_5,x_8\to 0$, all four square roots rationalize at leading power, and all 312 letters of $A_{\rm full}$ reduce to leading monomials in $x_2,x_5,x_8$ and the 18-letter transverse alphabet $\{\rho_i,1-\rho_i\}_{i=1}^3\cup\{\rho_i-\rho_j\}_{1\le i<j\le 3}$ together with its barred copy. We perform the analytic continuation to region $\sigma$ directly on the compact tensor representation without expanding the full symbol: the $116$-dimensional weight-two first-entry prefix is written in terms of products of first-entry logarithms, dilogarithms $-\operatorname{Li}_2(1-U)$, and the two four-mass boxes. Following the prescription of Ref.~\cite{dlz}, we analytically continue the logarithms and dilogarithms before taking MRK, while for the four-mass boxes we continue their leading Euclidean MRK limits. Extracting powers of $t$ and $\lambda_i$ yields the maximal-weight transverse symbols of $G^{(L)}$ and $Q^{(L)}$. For NMHV, we project $\cB_8$ of Eq.~\eqref{eq:BDS} onto individual gluon helicity components and divide by their tree values, denoting the resulting tree- and BDS-normalized component in region $\sigma$ by $\cB_{8,\sigma,h}$, while retaining the rational helicity prefactors.
To match the reference phase convention of Refs.~\cite{mrk,mrknll,mrkseven,mrkall,dlz}, we multiply the BDS-normalized amplitudes $e^{\cR_{8,\sigma}}$ and $\cB_{8,\sigma,h}$ by $\exp(\tfrac{t}{8}\Gamma_{\rm cusp}\delta_\sigma)$, where $\Gamma_{\rm cusp}$ is the cusp anomalous dimension of Sec.~\ref{sup:nmhv-components} and $\delta_\sigma$ is the real BDS phase of Eq.~(2.24) of Ref.~\cite{dlz} (for example, $\delta_{[4,7]}=\log\big|\rho_1/[(\rho_1-1)(\rho_3-1)]\big|^2$). Writing $G_L,Q_L$ (and $G_{h,L},Q_{h,L}$) for the homogeneous polynomials in $\lambda_i$ at loop order $L$ in $\cR_{8,\sigma}$ (and $\cB_{8,\sigma,h}$), and $[\,\cdot\,]_{a^Lt^2,d}$ for the coefficient of $a^Lt^2$ at rapidity-logarithm degree $d$, we have
\begin{align}
 \big[e^{\cR_{8,\sigma}+\frac{t}{8}\Gamma_{\rm cusp}\delta_\sigma}\big]_{a^4t^2,2}
     &= Q_4+\tfrac12\delta_\sigma G_3+\tfrac12 G_2^2,\nonumber\\
 \big[\cB_{8,\sigma,h}\,e^{\frac{t}{8}\Gamma_{\rm cusp}\delta_\sigma}\big]_{a^3t^2,1}
     &= Q_{h,3}+\tfrac12\delta_\sigma G_{h,2},
\end{align}
where products become shuffles at symbol level, and a reference coefficient multiplying $(2a)^L\lambda^{\boldsymbol k}/\prod_i k_i!$ carries a conversion factor $2^L/\prod_i k_i!$.

\emph{Checks against the literature.} We compare the maximal-weight transverse symbols of $G$ and $Q$ (excluding the weight-$(L+1)$ term $I$ and beyond-symbol zeta-valued completions) against Refs.~\cite{mrk,mrknll,mrkseven,mrkall,dlz} in the four contiguous negative-energy regions $[4,7]$, $[4,6]$, $[5,7]$, and $[5,6]$ as well as the noncontiguous ``zigzag'' region $Z=\{4,7\}$. Across all four contiguous regions, we find exact agreement for MHV LL through four loops, MHV $t^2$ NLL at three and four loops, three-loop NMHV LL for all four one-minus produced helicities, and three-loop NMHV $t^2$ NLL for $(-+++)$ and $(+-++)$. In the zigzag region $Z=\{4,7\}$, isolating the three-Reggeon exchange $\mathcal T_Z$ from $e^{\cR_{8,Z}+\frac{t}{8}\Gamma_{\rm cusp}\delta_Z}=1+t\mathcal W_Z+t^2\mathcal T_Z$ (and analogously for $\cB_{8,Z,h}$) via the four-region subtraction of Ref.~\cite{dlz} yields complete agreement with Ref.~\cite{dlz}: through four loops for MHV (including all six four-loop quadratic-logarithm coefficients) and at three loops for NMHV (all twelve linear-logarithm coefficients across the four one-minus helicities).

\subsection{Reduction to \texorpdfstring{$\mathbb R^{1,1}$}{R(1,1)} and its collinear limit}\label{sup:2d}

In two-dimensional kinematics, all eight external momenta are restricted to a $\mathbb R^{1,1}\subset\mathbb R^{1,3}$ plane with alternating light-cone directions. In momentum twistor space $\mathbb{CP}^3$, the odd twistors $Z_{1,3,5,7}$ lie on one projective line and the even twistors $Z_{2,4,6,8}$ on a skew projective line. Writing their two-component determinants as $\langle ij\rangle$ (odd labels) and $[ij]$ (even labels), every four-bracket with two odd and two even labels factorizes into $\pm\langle o_1o_2\rangle[e_1e_2]$, while brackets with three or more labels of the same parity vanish. The nine-dimensional kinematics collapses to two cross ratios~\cite{reduced,overlap},
\[
 v=\frac{\langle 13\rangle\langle 57\rangle}{\langle 17\rangle\langle 35\rangle},\qquad
 w=\frac{[24][68]}{[28][46]},
\]
on which the cyclic shift acts as $\cyc\,f(v,w)=f(w,1/v)$.

\emph{Extraction from 4D symbols.} Because four-brackets with three or four labels of the same parity vanish identically on $\mathbb R^{1,1}$ (causing $0/0$ indeterminacies in individual symbol letters), we regulate the limit by splitting $\mathbb C^4=\mathbb C^2_{\rm odd}\oplus\mathbb C^2_{\rm even}$ and deforming each momentum twistor into the complementary two-plane by a small parameter $\epsilon\to 0$:
\begin{equation}
 Z_{2j-1}(\epsilon)=\begin{pmatrix}\lambda_{2j-1}\\ \epsilon\,\eta_{2j-1}\end{pmatrix},\qquad
 Z_{2j}(\epsilon)=\begin{pmatrix}\epsilon\,\xi_{2j}\\ \tilde\lambda_{2j}\end{pmatrix}
 \qquad (j=1,2,3,4),
\end{equation}
where $\lambda_{2j-1},\tilde\lambda_{2j}\in\mathbb C^2$ encode the two cross ratios $(v,w)$ on the $\mathbb R^{1,1}$ locus (for instance, $(\lambda_1,\lambda_3,\lambda_5,\lambda_7)=\bigl(\binom{1}{0},\binom{0}{1},\binom{1}{1},\binom{1+v}{1}\bigr)$ and analogously for $\tilde\lambda_{2j}$ with $w$), while $\eta_{2j-1},\xi_{2j}\in\mathbb C^2$ are generic constant vectors specifying the transverse direction of approach. Under this deformation, a four-bracket scales as $\mathcal O(\epsilon^0)$ (even in $\epsilon$) for two odd and two even labels, $\mathcal O(\epsilon^1)$ (odd in $\epsilon$) for three labels of one parity and one of the other, and $\mathcal O(\epsilon^2)$ for four labels of the same parity.

Expanding each letter $\ell\in A_{\rm full}$ to its leading order $\ell(\epsilon)=c\,\epsilon^n\prod_a\beta_a^{q_a}+\mathcal O(\epsilon^{n+1})$ induces the symbol map $[\ell]\mapsto n[\epsilon]+\sum_a q_a[\beta_a]$, where the irreducible factors $\beta_a$ consist of the six physical letters~\eqref{eq:2d-alphabet} together with auxiliary transverse polynomials depending on $(\eta,\xi)$:
\begin{itemize}
 \item All $272$ rational letters reduce purely to $\{v,1+v,w,1+w\}$ together with $\epsilon$ and transverse factors.
 \item On the four-mass covers $r_A,r_B$, the bare roots reduce to $r_A=\frac{1-vw}{(1+v)(1+w)}+\mathcal O(\epsilon^2)$ and $r_B=\frac{v-w}{(1+v)(1+w)}+\mathcal O(\epsilon^2)$, while $\ell_{A,2k+1}$ and $\ell_{B,2k+1}$ ($k=0,1,2,3$) acquire factors $(1-vw)^{\mp2}$ and $(v-w)^{\mp2}$, respectively, at order $\epsilon^{\pm2}$. At $\epsilon=0$ the marks $m_1^{\rm box}=1/(1+w)$ and $\cyc\,m_1^{\rm box}=v/(1+v)$ coincide with roots of the respective box equations.
 \item On the alternating-edge covers $r_C,r_D$, every bracket $a_i,b_i$ in Eq.~\eqref{eq:edge-map} has two odd and two even labels and is therefore even in $\epsilon$. For the even edges, $M(0)=m_0\mathbf 1$ and
 \[
  M(\epsilon)=m_0\mathbf 1+\epsilon^2 M^{(2)}+\mathcal O(\epsilon^4),\qquad
 \Delta_{\rm even}=(\tr M)^2-4\det M=\epsilon^4\big[(\tr M^{(2)})^2-4\det M^{(2)}\big]+\mathcal O(\epsilon^6).
 \]
A one-site shift gives the expansion of $\Delta_{\rm odd}$. Consequently, the leading images of all $20$ letters associated with $r_C,r_D$ depend purely on the transverse deformation $M^{(2)}$ and project to zero along the six physical directions~\eqref{eq:2d-alphabet}.
\end{itemize}
Substituting this leading-term map into every slot of the complete four-loop MHV symbol $R_4$ (and three-loop NMHV symbol $B_3$), all occurrences of the regulator $[\epsilon]$ and of every transverse deformation factor cancel identically, leaving finite, approach-independent symbols on the six-letter alphabet~\eqref{eq:2d-alphabet}.

For NMHV, the 35 four-dimensional five-brackets collapse on $\mathbb R^{1,1}$ to nine products of reduced Grassmann invariants $(abc)[def]$ with odd triples $(135),(137),(157)$ and even triples $[246],[248],[268]$. In the BDS-subtracted convention of Eqs.~(2.13) and~(3.4) of Ref.~\cite{reduced}, writing $C_{abc;def}$ for the symbol coefficient of $(abc)[def]$, the four-term identities express all nine components in terms of two independent seed symbols $s_1=\Sym(f_1^{(3)})=\cyc^{-1}C_{135;268}$ and $s_2=\Sym(f_2^{(3)})=2C_{135;268}-C_{137;248}$:
\begin{align}\label{eq:2d-nmhv-components}
 C_{135;246}&=s_1+\cyc s_1+\cyc^3 s_1-s_2, &
 C_{135;248}&=-\cyc s_1+\cyc^2 s_1, &
 C_{135;268}&=\cyc s_1, \nonumber\\
 C_{137;246}&=-s_1-\cyc s_1+s_2, &
 C_{137;248}&=2\cyc s_1-s_2, &
 C_{137;268}&=s_1-\cyc s_1, \nonumber\\
 C_{157;246}&=s_1+\cyc s_1+\cyc^2 s_1-s_2, &
 C_{157;248}&=-\cyc s_1-\cyc^2 s_1+s_2, &
 C_{157;268}&=\cyc s_1+\cyc^2 s_1+\cyc^3 s_1-s_2.
\end{align}

\emph{Overlapping $A_2$ sectors and 4D correspondence.} Directly mirroring the 4D non-mixing of distinct quadratic covers proved in Sec.~\ref{sup:rootsectors}, neither the $76\,450$-word reduced four-loop MHV symbol $\Sym(r_4)$ nor the three-loop NMHV seeds $s_1,s_2$ contain any word with both mixing letters $v-w$ (from $r_B$) and $1-vw$ (from $r_A$). Moreover, each reduced symbol splits into two \emph{individually integrable} $A_2$ sectors~\cite{overlap}, one on $\{v,1+v,w,1+w,v-w\}$ and the other on $\{v,1+v,w,1+w,1-vw\}$. Explicitly, assigning all $(v-w)$-words to the first summand and letting $h_i=c(i,\,v{-}w)-c(v{-}w,\,i)$ at any pair of adjacent slots with ordinary spectators ($i\in\{v,1+v,w,1+w\}$ ordered as $0,1,2,3$), the vanishing residue at $v=w$ forces $h_2=-h_0$ and $h_3=-h_1$, leaving the regular mixed wedge
\begin{equation}
 \left(\frac{h_0}{vw}+\frac{h_1}{(1+v)(1+w)}\right)\mathrm dv\wedge\mathrm dw.
\end{equation}
Canceling this wedge fixes the differences of ordinary-letter coefficients under adjacent $v\leftrightarrow w$ swaps; setting concatenated one-variable words to zero constructs an integrable $(v-w)$ summand for $\Sym(r_3)$, $\Sym(r_4)$, $s_1$, and $s_2$, and subtracting it leaves an integrable $(1-vw)$ summand (unique up to ordinary-alphabet integrable symbols).

The factorization and replacement relations~\eqref{eq:2d-fifth}--\eqref{eq:replacement} are the exact $\mathbb R^{1,1}$ images of the 4D common four-mass prefix~\eqref{eq:common4} of Sec.~\ref{sup:rootsectors}. Setting $z_B=w/(1+w)$ and $\bar z_B=v/(1+v)$ in Eq.~\eqref{eq:letter-box} reduces the two four-mass box symbols $B_B,B_A$ to
\begin{equation}
 B_{v-w}=\tfrac12\left([(1+v)(1+w)]\otimes\Big[\frac{v}{w}\Big]
       -[vw]\otimes\Big[\frac{1+v}{1+w}\Big]\right),\qquad
 B_{1-vw}=\cyc B_{v-w}.
\end{equation}
Because the slot-two box-odd letters rationalize into purely ordinary letters on $\mathbb R^{1,1}$, the mixing letters $m\in\{v-w,1-vw\}$ enter only in slots $3,4,5$. At one loop lower, the mixed sectors of $\Sym(r_3)$ and the two-loop NMHV seed $\Sym(f_1^{(2)})$ factorize as
\[
 \Sym(r_3)_{\rm mix}=\sum_{m\in\{v-w,1-vw\}} B_m\otimes[m]\otimes T_m,\qquad
 \Sym(f_1^{(2)})_{\rm mix}=2\,B_{1-vw}\otimes[1-vw]\otimes[vw],
\]
which fixes the weight-three MHV tails $T_m$. These tails admit a compact $32$-word representation: for $\alpha=[v]$, $\beta=[(1+v)^2/v]$ and a word $a_1\cdots a_n$ in $\alpha,\beta$, letting $\bar a_i$ replace $v$ by $w$ and defining the path-composition symbol $\mathcal L(a_1\cdots a_n)=\sum_{j=0}^n(-1)^j(\bar a_j\cdots\bar a_1)\shuffle(a_{j+1}\cdots a_n)$, we find
\begin{equation}
 T_{v-w}=-6\mathcal L(\alpha\alpha\alpha)-2\mathcal L(\beta\alpha\beta),\qquad
 T_{1-vw}=\cyc T_{v-w}.
\end{equation}

At the next loop order, the 4D common-prefix relation~\eqref{eq:common4} descends directly to slot five. Let $\Pi_{j,m}$ retain words with the mixing letter $m$ in slot $j$, so that $\Pi_5^{\rm mix}=\Pi_{5,v-w}+\Pi_{5,1-vw}$. In NMHV, the second seed $s_2$ has no mixing letter in slot five, while the first seed $s_1$ fixes the weight-four prefix $G_m$ via
\begin{equation}
 \Pi_{5,1-vw}s_1=2\,G_{1-vw}\otimes[1-vw]\otimes[vw],\qquad
 G_{v-w}=-\cyc G_{1-vw},
\end{equation}
where the minus sign follows from $\cyc[1-vw]=[v-w]-[v]$ and $\cyc[vw]=[w]-[v]$. The exact same prefix $G_m$ multiplies $[m]\otimes T_m$ in the four-loop MHV remainder, reproducing Eq.~\eqref{eq:2d-fifth} across all $7\,744+7\,680=15\,424$ words with a mixing letter in slot five (unchanged for the BDS-normalized MHV amplitude since $\tfrac12\Sym(r_2)\shuffle\Sym(r_2)$ uses only ordinary letters). Likewise, the 4D identity $\Pi_{2,s}P_s^{(4)}=B_s\otimes K_s$ of Sec.~\ref{sup:rootsectors} descends to projecting slot three of $G_m$ onto $m$:
\begin{equation}
 \Pi_{3,m}G_m=B_m\otimes[m]\otimes H_m,\qquad
 H_m=6[vw]+4[(1+v)(1+w)]-16[m]=6[u_sv_s]-8[r_s^2],
\end{equation}
where $u_sv_s=vw/[(1+v)(1+w)]^2$ and $r_s^2=m^2/[(1+v)(1+w)]^2$ for both $s=B$ ($m=v-w$) and $s=A$ ($m=1-vw$). Because $s_2$ has no slot-five mixing letters, applying Eq.~\eqref{eq:2d-nmhv-components} extends the replacement~\eqref{eq:replacement} to all nine reduced NMHV components. The table below summarizes the exact word counts in $\Sym(r_4)$, $s_1$, and $s_2$ by the exact set of slots occupied by a mixing letter (all remaining slots being ordinary):
\[
\begin{array}{c|rr|rr|rr}
 &\multicolumn{2}{c|}{\Sym(r_4)}&\multicolumn{2}{c|}{s_1}&\multicolumn{2}{c}{s_2}\\
 \text{Slots}& v{-}w & 1{-}vw & v{-}w & 1{-}vw & v{-}w & 1{-}vw\\ \hline
 3&5632&6420&256&400&320&400\\
 4&7476&7862&224&432&288&340\\
 5&5568&5184&0&324&0&0\\
 3,4&944&1120&64&120&64&100\\
 3,5&1024&1280&0&80&0&0\\
 4,5&896&896&0&56&0&0\\
 3,4,5&256&320&0&20&0&0
\end{array}
\]

\emph{Independent collinear check from the flux-tube OPE.} As an independent check of the reduced MHV remainder, let $d_w$ strip an initial $[w]$ entry and let $K$ be the one-loop flux-tube energy kernel, acting on $v^{iu}$ by multiplication by $h(u)=\psi(1+iu)+\psi(1-iu)-2\psi(1)$ (with $\psi$ the digamma function). At $k+1$ loops ($k=1,2,3$), $k$ insertions of the one-loop flux-tube energy predict the leading $\log^k w$ collinear behavior at fixed $v$ and $w\to 0$~\cite{gmsv}; at four loops ($k=3$),
\begin{equation}
 d_w^3\Sym(r_4)
 =-2[1+w]\shuffle\Sym\bigl(K^3\log(1+v)\bigr),
 \label{eq:collinear-kernel}
\end{equation}
where the $1/k!$ from exponentiating the energy cancels the $k!$ from iterated monodromy, so the coefficient of $w^n$ on the right equals $3!$ times the symbol of the $w^n\log^3 w$ coefficient in $r_4$. Writing $\widehat h(s)=h(-is)$ and expanding around the Mellin poles $s=n+t$ ($n=1,2,\ldots$), omitting zeta values, gives
\begin{equation}
 t\widehat h(n+t)=1+t\left(2\sum_{i=1}^{n-1}\frac{1}{i+t}+\frac{1}{n+t}\right),
\end{equation}
so the residue multiplying $v^n(\log v)^j/j!$ is $(-1)^{n+1}[t^{k-j}]\{(t\widehat h(n+t))^k/(n+t)\}$. Reducing the resulting finite harmonic sums via quasi-shuffle identities and summing over $n$ yields $3$, $7$, and $15$ harmonic-polylogarithm words in $\{[v],[1+v]\}$ at $L=2,3,4$; at four loops, ordering the $16$ length-four words lexicographically from $0000$ to $1111$ (with $0=[v]$, $1=[1+v]$), the coefficients of $-2\Sym(K^3\log(1+v))$ are
\begin{equation}
 (0,-2,-6,12,-6,24,24,-48,-2,16,24,-48,12,-48,-48,96).
\end{equation}
Shuffling with $[1+w]$ yields $9$, $28$, and $75$ words at two, three, and four loops, matching $d_w^k\Sym(r_{k+1})$ identically at all three loop orders (testing the four-loop coefficient of $\log^3 w$ to all powers in $w$).

\end{document}